\documentclass{aa}
\usepackage[switch]{lineno}

\usepackage[utf8]{inputenc}
\usepackage{graphicx}
\usepackage{txfonts}
\usepackage{mathtools}

\usepackage{color}
\usepackage{xcolor}
\newcommand{\kmax}{k_{\mathrm{max}}}
\usepackage{amsfonts,amsmath,amsbsy,mathtools,amssymb}
\allowdisplaybreaks
\usepackage{bm}
\usepackage[labelfont=bf,small]{caption}
\usepackage[utf8]{inputenc}
\usepackage{blindtext}
\usepackage{cancel}
\usepackage{subfigure}
\usepackage{verbatim}
\usepackage[hypertexnames=true, colorlinks=true, citecolor=blue,
            linkcolor=blue, urlcolor=blue]{hyperref}
\usepackage{lipsum}
\usepackage{bbold}
\usepackage{slashed}
\usepackage{enumitem}
\usepackage{fancyhdr}
\usepackage{tikz}
\usepackage{parskip}
\usepackage{soul}
\setul{0.5ex}{0.3ex}
\setulcolor{red}
\usepackage{ulem}
\usepackage{multirow}
\usepackage{nicematrix}

\begin{document}

\title{Analytical Modeling of Cross-Covariances for Joint Full-Shape and BAO Analyses}

\author{G. Gambardella \inst{1,2}\thanks{\email{ggambardella@ice.csic.es}}
        \and
        E. Sarpa\inst{3,4}
        \and 
        M. Crocce \inst{1,2}
        \and
        S. Radinović \inst{1,2,5}
        \and
        B. Camacho Quevedo \inst{6,3,4}
        \and
        A. G. Sánchez \inst{7}
        \and
        M. K\"archer \inst{8}
        \and
        E. Sefusatti\inst{3,4,9}}
   \institute{
   Institute of Space Sciences (ICE, CSIC), Campus UAB, Carrer de Can Magrans, s/n, 08193 Barcelona, Spain
   \and 
   Institut d'Estudis Espacials de Catalunya (IEEC), Carrer Gran Capit{\'a} 2-4, 08034 Barcelona, Spain
   \and
   INAF-Osservatorio Astronomico di Trieste, Via G. B. Tiepolo 11, 34143 Trieste, Italy
   \and
   IFPU, Institute for Fundamental Physics of the Universe, via Beirut 2, 34151 Trieste, Italy
   \and
   Institute of Theoretical Astrophysics, University of Oslo, P.O. Box 1029 Blindern, 0315 Oslo, Norway
   \and
   International School for Advanced Studies (SISSA), Via Bonomea 265, 34136 Trieste TS, Italy
   \and 
   Max Planck Institute for Extraterrestrial Physics, Giessenbachstr. 1, 85748 Garching, Germany
   \and
   Dipartimento di Fisica "Aldo Pontremoli", Universit\`a degli Studi di Milano, Via Celoria 16, 20133 Milano, Italy
   \and
   Sezione di Trieste (INFN), Via Valerio 2, 34127 Trieste TS, Italy}

 \abstract{Joint analyses combining pre-reconstruction full-shape (FS)
two-point statistics with post-reconstruction baryon acoustic oscillation
(BAO) measurements, compressed into the Alcock--Paczyński (AP) parameters,
are a powerful avenue for cosmological inference from galaxy clustering.
Since the two observables are extracted from the same density field, their
combination requires an accurate model of their cross-covariance. In this
work we derive a complete analytical model of the FS--BAO cross-covariance,
extending previous approximate treatments to the full anisotropic case,
treating $\alpha_\parallel$ and $\alpha_\perp$ separately and propagating
the complete set of nuisance parameters of the BAO template, both in Fourier
and configuration space. 
We validate it against 300 comoving outputs of $N$-body
simulations from the \textsc{Minerva} suite at $z=1$ and 1000 light-cone mocks from
the Euclid Large Mocks, covering four redshift bins between $z=0.9$ and
$z=1.8$ with a survey footprint. The analytical predictions reproduce the
numerical uncertainties on the AP parameters to better than $6\%$, and the
FS--BAO cross-covariance with reduced $\chi^2$ values between $0.96$ and
$1.04$.
In joint FS+BAO cosmological analyses, analytical and numerical covariances yield
marginalised means and posteriors that typically agree within $2\%$, with
systematic residual differences only in the uncertainty of the Hubble parameter
$h$ that are consistent with the noise of the mock-based estimate.
Most notably, neglecting the cross-covariance systematically underestimates parameter errors, by up to $\sim 10\%$ in $h$ in $\Lambda$CDM and $8\%$ in both $h,w_0$ in $w$CDM. This impact likely increases at lower redshifts.
The FS--BAO cross-covariance therefore cannot be neglected in the
analysis of Stage~IV surveys such as \textit{Euclid} and DESI, and our
analytical model provides an accurate alternative to large simulation
ensembles.}


   \maketitle
\section{Introduction}

In the last decades the study of the large scale structure of the Universe using galaxy clustering has experienced significant advances. Mapping the three-dimensional distribution of galaxies can be used to extract cosmological information in several ways, from the modelling of the baryonic acoustic oscillations (BAO) feature \citep{Eisenstein_2005} to the full-shape (FS) of the galaxy clustering signal \citep{Adame_2025}.

The BAO feature is manifested in the two-point correlation function as a localized peak and as a series of wiggles in the power spectrum.
In practice, cosmological information from the BAO feature is extracted by fitting the  Alcock--Paczy\'nski (AP) parameters \citep{Alcock1979}.
To maximize the information coming from the analysis of the BAO features, a density-field reconstruction algorithm is typically applied \citep{Eisenstein2007, Padmanabhan2009}.
BAO reconstruction aims to displace galaxies back toward their initial positions, partially reversing the effects of non-linear motions and thereby sharpening the acoustic peak or wiggles.

While BAO measurements primarily provide constraints on the geometric properties of the universe \citep{Alam2017,Adame_2025}, full-shape analyses examine the power spectrum (and/or correlation functions) as a function of scale and redshift, offering sensitivity not only to the expansion history but also to the growth of cosmic structures and the statistical properties of the initial density field \citep{d_Amico_2020,Kobayashi:2021oud,Ivanov_2020,Philcox_2022}. Combining a reconstructed BAO analysis and a pre-reconstruction full-shape analysis \citep{Bautista2018,Gil_Mar_n_2022,Chen_2022,Philcox_2022, Adame_2025} can yield complementary constraints on cosmological parameters, in particular for the Hubble parameter, to a level competitive with the CMB \citep{Philcox_2020,Planck2020}, assuming $\Lambda$CDM. 

However, since the two observables are extracted from the same underlying density field on similar scales, they are correlated, making an accurate description of their cross-covariance essential for a joint analysis. Correspondingly, an accurate modeling of the FS--BAO cross-covariance is a key ingredient in view of ongoing Stage~IV galaxy surveys such as \textit{Euclid} \ \citep{Mellier2025} and DESI \ \citep{Aghamousa2016}. These experiments will deliver high-precision measurements of galaxy clustering, making a robust analytical framework for the cross-covariance an essential tool to ensure a reliable interpretation of the joint full-shape and BAO information.  

Several approaches have been proposed to perform such a joint analysis, differing in the level of compression at which the two observables are combined \citep{Gil_Mar_n_2022}. These range from combining the full pre- and post-reconstruction power spectrum multipoles directly, to working with compressed BAO variables such as the  AP distortions (defined in Sect.~\ref{sec:AP}), with the latter shown to be nearly optimal. 
When combining the two-point statistics directly at the level of the multipoles, an analytical description of the cross-covariance between pre- and post-reconstruction clustering statistics has recently been developed \citep{Zhao_2024,2026arXiv260212343M}.

In this work we instead use the compressed-variables approach and follow \citet{Philcox_2020}, who derived a first analytical forecast for the cross-covariance, while relying in practice on numerical mock estimates due to the absence of a complete analytical treatment.
Building on this insight, we provide exactly such a framework, extending the analytical description to include the full anisotropic information of 3D clustering and to account for the complete set of nuisance parameters in the BAO analysis. 
We develop the formalism both in Fourier and in configuration space,
showing that the two descriptions are theoretically equivalent.
We validate the method against 300 periodic-box $N$-body simulations
from the \textsc{Minerva} suite in both spaces, and in a survey-like setting using 1000 light-cone
realisations from the Euclid Large Mocks (ELM), combining four redshift bins
in a joint likelihood analysis with a nontrivial angular footprint. For the ELM catalogues we focus on the Fourier-space analysis, as the
convolution with the survey window function is naturally handled through
the mixing matrix within existing spectroscopic pipelines; while the
extension to configuration space would require dedicated tools for the
window function in that space, which are not yet part of standard
analysis codes.

The paper is structured as follows. In Sect.~\ref{sec:Simulations and Clustering Measurements} we describe the simulations and measurements used in this work, including the density reconstruction algorithm. In Sect.~\ref{sec:Theoretical Modeling} we introduce the theoretical models and present our analytical prescription for the FS–BAO cross-covariance. Section~\ref{sec:Cosmological Inference} details the joint FS and BAO cosmological inference setup. In Sect.~\ref{sec:results} and Sect.~\ref{sec:Impact on cosmological analysis} we present the validation  of the analytical cross-covariance against numerical estimates and discuss its impact on cosmological constraints, respectively. We conclude in Sect.~\ref{sec:conclusion}.

\section{Simulations and Clustering Measurements}\label{sec:Simulations and Clustering Measurements}

\subsection{N-body dataset at a single comoving snapshot}

To validate our analytical predictions, we compare them with numerical covariances obtained from a set of 300 N-body realizations from the \textsc{Minerva} simulation catalog \citep{Grieb2016}. These are a set of large-volume N-body simulations run using \texttt{GADGET-3} \citep{Springel_2005}. Each realization is a cubic box of side length $1500 \ h^{-1}\mathrm{Mpc} $ with $1000^3$ dark-matter particles.
Their cosmology is described in Table \ref{tab:cosmology}, assuming the $\Lambda$CDM model, and corresponds to the best fit values from the WMAP + BOSS DR9 analysis \citep{S_nchez_2013}.
The particle mass in the simulations is $m_{p} \simeq 2.67\times 10^{11} h^{-1} M_{\odot}$ and the initial conditions at $z_{i}=63$ are evolved with second-order Lagrangian perturbation theory.

\begin{table}[ht]
\centering
\caption{Cosmological parameters for the set of 300 \textsc{Minerva} and 1000 ELM simulations. Both sets assume massless neutrinos, $M_\nu=0$.}
\label{tab:cosmology}
\smallskip
\renewcommand{\arraystretch}{1.3}
\smallskip
  \begin{tabular}{|c|c|c|c|c|c|}
    \hline 
    dataset & $h$ & $\Omega_{\rm m}$& $\Omega_{\rm b}$& $10^9 A_{\rm s}$& $n_{\rm s}$ \\ 
    \hline
    \textsc{Minerva} & $0.695$ & $0.285$ & $0.046$ & $2.25$ & $0.9632$ \\
     \hline
    ELM & $0.670$ & $0.320$ & $0.049$ & $2.10$ & $0.9600$ \\
    \hline
  \end{tabular}
\end{table}
For this work we only consider halos, with a minimum mass of $M \simeq 2.67\times 10^{12} h^{-1} M_{\odot}$, from the comoving snapshots at redshift $z=1$. Further information of the sample is given in Table \ref{tab:samples}.

\subsection{Approximate N-body dataset in the light-cone}

To extend the validation to survey-like conditions and higher statistical power, we additionally make use of the EUCLID Large Mocks (ELM), a suite of $N_{\rm m} = 1000$ mock galaxy catalogues in the light-cone presented in \citet{Euclid:2025lfa}. These were generated with the \texttt{PINOCCHIO}\ approximate N-body code \citep{Monaco:2001jg,Monaco:2013qta, Munari:2016aut}, with the parent simulations run in periodic boxes of side length $3380\, h^{-1}\mathrm{Mpc}$, with $6144^3$ particles, corresponding to a particle mass of $m_{p} \simeq 1.5\times 10^{10} h^{-1} M_{\odot}$. As in the \textsc{Minerva} case, dark matter haloes are identified down to a minimum of 10 particles, corresponding to a mass of $1.5\times 10^{11}\,h^{-1} M_{\odot}$. Galaxies are placed in halos following a Halo Occupation Distribution (HOD) prescription for a flux limited sample in the $H_\alpha$ emission line. Their cosmology is described in Table~\ref{tab:cosmology}, assuming a flat $\Lambda$CDM\ model consistent with \textit{Planck} 2018 \citep{Planck2020}.

\begin{table}
\centering
\caption{Effective redshift, comoving volume, comoving mean number density, and inferred clustering bias of the \textsc{Minerva} halo catalogue and the ELM galaxy samples.}
\label{tab:samples}
\smallskip
\renewcommand{\arraystretch}{1.3}
\smallskip

\begin{tabular}{|c c c c c|}
\hline
$z$-bin & $z_\mathrm{eff}$ & $V~[h^{-3}\,\mathrm{Gpc}^{3}]$ & $\bar{n}\,[h^3\mathrm{Mpc}^{-3}]$ & $b$ \\
\hline
\multicolumn{5}{|c|}{\textsc{Minerva} halo catalogue (comoving output)} \\
$-$ & $1.00$ & 3.375 & $0.00124$ & 1.9 \\
\hline
\multicolumn{5}{|c|}{ELM HOD galaxies (light-cone)} \\
$0.9$--$1.1$ & $1.00$ & $1.46$ & $0.00129$ & $1.6$ \\
$1.1$--$1.3$ & $1.20$ & $1.69$ & $0.00086$ & $1.9$ \\
$1.3$--$1.5$ & $1.40$ & $1.85$ & $0.00058$ & $2.1$ \\
$1.5$--$1.8$ & $1.65$ & $2.99$ & $0.00034$ & $2.9$ \\
\hline
\end{tabular}
\end{table}

ELM catalogs are defined with a $30^\circ$-radius circular footprint, corresponding to an effective sky area of $2763\,\mathrm{deg}^2$. In this way, their comoving volume is fully contained in the parent simulation box, avoiding repetition and making them particularly useful for covariance estimation. These catalogs include only the survey angular mask, with no additional observational effects applied. We then select four redshift bins between $z=0.9$ and $z=1.8$, whose properties are summarized in Table~\ref{tab:samples}.

\subsection{Density-field reconstruction}
\label{sec:reconstruction}

In the observed galaxy distribution, non-linear structure formation
and large-scale flows displace galaxies from their initial Lagrangian
positions, broadening the BAO peak in the correlation function and
damping the corresponding oscillations in the power spectrum.
Standard reconstruction estimates these displacements from the
observed density field using the Zel'dovich approximation
\citep{Eisenstein2007}. The estimated displacement is used to shift both
galaxies and a random catalogue sampling the selection function.
The reconstructed density field is then defined as the difference
between the displaced-galaxy and shifted-random overdensities,
\begin{equation}
    \delta_{\rm rec}^{s}
    = \delta_{\rm d}^{s} - \delta_{\rm s}^{s}.
    \label{eq:reconstructed_density}
\end{equation}
This combination restores large-scale clustering modes suppressed
by shifting the galaxies alone, while reducing non-linear BAO
damping and improving the precision of BAO-scale measurements
\citep{Padmanabhan2012,euclidcollaboration2026textiteuclidpreparationbaryonacoustic}.

We reconstruct the \textsc{Minerva} simulations and ELM mocks using
the \textsc{MultiGridReconstruction} algorithm, originally developed
by Martin~J.~White\footnote{\url{https://github.com/martinjameswhite/recon_code/blob/master/notes.pdf}}
and implemented in the \textsc{pyrecon}\footnote{\url{https://github.com/cosmodesi/pyrecon}}
Python package. The algorithm estimates the real-space Zel'dovich
displacement field, $\boldsymbol{\psi}_{\rm ZA}$, from the smoothed
galaxy overdensity, accounting for the linear bias and redshift-space
distortions. Assuming an irrotational displacement field, the
resulting potential equation is solved in configuration space using
a multigrid relaxation scheme. We refer to
\citet{euclidcollaboration2026textiteuclidpreparationbaryonacoustic}
for a detailed description of the reconstruction formalism and
numerical implementation.

We adopt the symmetric reconstruction convention, \textsc{RecSym},
in which galaxies and random objects are shifted by the same
estimated redshift-space displacement,
\begin{equation}
    \boldsymbol{x}'
    = \boldsymbol{x}
    - \boldsymbol{\psi}_{\rm ZA}(\boldsymbol{x})
    - f\left[
        \boldsymbol{\psi}_{\rm ZA}(\boldsymbol{x})
        \cdot\hat{\boldsymbol{n}}(\boldsymbol{x})
      \right]\hat{\boldsymbol{n}}(\boldsymbol{x}),
    \label{eq:recsym_shift}
\end{equation}
where $f$ is the linear growth rate and
$\hat{\boldsymbol{n}}$ is the line-of-sight unit vector.
The displacement is evaluated at the original position of each
object. This prescription preserves the large-scale
redshift-space distortions in the reconstructed clustering signal
\citep{Chen2019} and has been validated in DESI and \textit{Euclid} analyses
\citep{Chen2024,euclidcollaboration2026textiteuclidpreparationbaryonacoustic}.

The reconstruction requires the galaxy and random catalogs,
the linear bias $b$, the growth rate $f$, the Gaussian smoothing
scale $R_{\rm s}$, and the mesh resolution.
For each catalogue we adopt the linear bias inferred from its own pre-reconstruction clustering: $b=1.9$ for \textsc{Minerva}, and the values listed in Table~\ref{tab:samples} for the four ELM bins. The growth rate is computed in the fiducial cosmology at the corresponding redshift.
In all cases, we use a Gaussian filter
$\mathcal{S}(k;R_{\rm s})=\exp(-k^2R_{\rm s}^2/2)$ with
$R_{\rm s}=15\,h^{-1}\,\mathrm{Mpc}$
\citep{Ross2017,Bautista2018,Paillas2025}.
We choose a mesh spacing $L_{\rm cell}\leq R_{\rm s}$ to resolve
the smoothed displacement field, adopting
$L_{\rm cell}=10\,h^{-1}\,\mathrm{Mpc}$ for \textsc{Minerva}
and for the ELM the largest cell dimension ranges from $8.8\,h^{-1}\,\mathrm{Mpc}$ in the lowest bin to $12.1\,h^{-1}\,\mathrm{Mpc}$ in the highest.
The two datasets require different treatments of the geometry.
For \textsc{Minerva}, we adopt the plane-parallel approximation,
with a fixed line of sight, and extend the catalogs periodically
as described below. For ELM, we use the standard survey
implementation, with a position-dependent line of sight directed
from the observer to each object and random catalogs tracing
the angular and radial selection functions. The displacement
estimation and catalog shifts otherwise follow the same procedure.

\subsubsection{Periodic extension of the \textsc{Minerva} catalogs}
\label{sec:reconstruction_minerva}

As the \textsc{Minerva} simulations have a uniform selection
function within the periodic volume, we construct a uniformly
distributed random catalog with a number density 50 times
that of the galaxy sample to suppress random shot noise.

To account for the periodic continuation of the density field
while retaining the same reconstruction solver, we replicate
the galaxy and random catalogs before grid interpolation.
For a cubic simulation box of side $L$, we construct a
$3\times3\times3$ tiling by applying offsets
$\Delta\boldsymbol{x}=L(i,j,k)$, with
$i,j,k\in\{-1,0,1\}$, preserving the original object weights.
We retain only objects within the original volume and a
surrounding buffer of thickness
$\Delta_{\max}=300\,h^{-1}\,\mathrm{Mpc}$ \citep{Sarpa2019}.
The extended catalogs provide the density field used for
smoothing and displacement estimation.
After reconstruction, we retain only objects belonging to the
original, untranslated copies of the catalogs and wrap their
displaced positions into the fundamental simulation box.

\subsection{Clustering measurements}

We measure pre- and post-reconstruction redshift-space power spectrum (PS) monopole, quadrupole, and hexadecapole with the public code \texttt{Pypower}\footnote{\url{https://github.com/cosmodesi/pypower}}\citep{2017JCAP...07..002H}, which compute the multipoles in cubic boxes and in the plane-parallel approximation, taking advantage of an interlaced grid technique \citep{Sefusatti_2016}.
We bin the power spectrum multipoles with a spacing $\Delta k$ of twice the fundamental frequency $k_f = 2\pi/{L_{box}}\simeq0.0042 h \
\mathrm{Mpc}^{-1}$, for a total of 64 bins per multipole, covering a range from $k_{\rm min} = k_f$ up to $\simeq 0.54\,h\,\mathrm{Mpc}^{-1}.$

For the pre- and post-reconstruction two-point correlation function (2PCF) measurements, we use the public code \texttt{PyCorr}\footnote{\url{https://github.com/cosmodesi/pycorr}}, which provides a \texttt{Python} interface to the \texttt{Corrfunc} pair-counting code \citep{2020MNRAS.491.3022S, 10.1007/978-981-13-7729-7_1}. The 2PCF was computed in configuration space using 39 linearly spaced bins covering a range of separations from 40 to 160 $h^{-1} \mathrm{Mpc}$, since extending the measurements to larger separations does not add appreciable BAO information.

For the ELM catalogues the plane-parallel approximation no longer holds, and the multipoles are measured with the FKP estimator \citep{1994ApJ...426...23F} and a local line of sight \citep{Yamamoto2006}, using a random catalogue with $50$ times the number density of the data so that its shot-noise contribution is subdominant. The measurements are carried out within an enclosing box of side $L=7000\,h^{-1}$Mpc, with fundamental frequency $k_{\rm f}=2\pi/L\simeq8.98\times10^{-4}\,h\,\mathrm{Mpc}^{-1}.$
Multipoles are then rebinned on a common $k$-grid across the four redshift bins, with $N=99$ bins of spacing $\Delta k \simeq 0.0054\,h\,\mathrm{Mpc}^{-1}$, spanning $k_{\rm min}\simeq0.0091\,h\,\mathrm{Mpc}^{-1}$ to $k_{\rm max}\simeq0.536\,h\,\mathrm{Mpc}^{-1}$.
We use these measurements also to estimate numerical covariances both for PS and 2PCF multipoles.
\section{ Theoretical Modeling}\label{sec:Theoretical Modeling}

\subsection{Clustering signal}

\subsubsection{BAO template}\label{sec:BAO-template}
In this section, we introduce the theoretical template adopted to extract BAO information from two-point functions measurements.
As already discussed in Sect.~\ref{sec:reconstruction} here we adopt the \textsc{RecSym} reconstruction scheme \citep{Chen2019}, following the framework introduced in \citet{Beutler_2016}. Within this approach, the anisotropic two-dimensional power spectrum for both pre-reconstruction and post-reconstruction measurements is modeled as
\begin{equation}\label{full:Beutler}
    P(k, \mu) = P^{sm}(k,\mu)
    \left[ 1 +  \frac{ \bigl ( P_{\text{lin}}(k)-P^{sm}_{\text{lin}}(k)\bigr )}{P^{sm}_{\text{lin}}(k)}\textrm{e}^{-\frac{k^2 \mu^2 \Sigma^2_\parallel + k^2 (1 - \mu^2) \Sigma^2_\perp}{2}} \right] \ , 
\end{equation}where  $\mu\equiv \hat{k}\cdot\hat{n}$ is the cosine of the angle between the wavevector and the line of sight and $P^{\rm sm}_{\rm lin}(k)$ denotes the no-wiggle linear power spectrum as defined in \citet{EisenstainHu1998}. The parameters $\Sigma_\parallel$ and $\Sigma_\perp$ represent the characteristic BAO damping scales along and perpendicular to the line of sight, respectively, and mimic the non-linear evolution of the BAO feature.
The smooth component of the power spectrum is given by
\begin{equation}
\label{Psmoothed}
P^{\rm sm}(k,\mu)
=\frac{\left(b_1+f\mu^2\right)^2}
     {\left(1+\frac{k^2\mu^2\Sigma_s^2}{2}\right)^2}
P^{\rm sm}_{\rm lin}(k),
\end{equation}
where 
$b_{1}$ is the linear galaxy bias and 
$f$ is the linear growth rate of structure.
In the previous equation the numerator corresponds to the linear Kaiser effect \citep{Kaiser1987},  while the denominator models small-scale Fingers-of-God Lorentzian damping through the parameter $\Sigma_s$. 

In addition to accurately capturing the BAO feature, the model must also reproduce the broadband shape of the power spectrum and remain consistent with perturbation theory predictions on large scales. To achieve this, we include an additive broadband contribution for each multipole, parameterized as a polynomial in $k$. The final model for the power spectrum multipoles therefore reads
\begin{align}
\label{Ptotale}
P^{\rm tot}_{\ell}(k) &= \frac{2\ell + 1}{2} \int_{-1}^{1} \textrm{d}\mu \left [ P(k,\mu) \mathcal{L}_{\ell}(\mu) \right ]  + A_{\ell}(k), \nonumber \\
A_{\ell}(k) &= \sum_{i=1}^{6} \frac{a_{\ell,i}}{k^{4-i}},
\end{align}
where the coefficients $a_{\ell,i}$ are nuisance parameters marginalized in the fitting procedure and $\mathcal{L}_{\ell}$ denotes the Legendre polynomial of order $\ell$.

As anticipated, the same model can describe both the pre- and post-reconstruction power spectrum, with the difference residing in the values taken by the bias, damping and broadband terms.

This theoretical framework can be straightforwardly extended to configuration space. The 2PCF multipoles can be obtained via a Hankel transform, assuming the plane-parallel approximation, of the power spectrum multipoles $P_{\ell}(k)$ computed in Eq.~\eqref{Ptotale} (without the addition of the broad band terms),
\begin{equation}
\label{hankel}
\xi_{\ell}(s)=
\textrm{i}^{\ell}
\int_{0}^{\infty}
\frac{\mathrm{d}k}{2\pi^2}\,
k^2\, j_{\ell}(k s)\, P_{\ell}(k),
\end{equation}
where $j_{\ell}$ denotes the spherical Bessel function of order $\ell$.

The full anisotropic 2PCF is then reconstructed by resumming the multipoles as \begin{equation}\label{anisotropic2pcf}
    \xi(\mu, s) = \sum_{l=0,2,4} \xi_{\ell}(s) \  \mathcal{L}_{\ell}(\mu).
\end{equation}
The final model for the correlation function multipoles is then given by
\begin{align}
\label{BB:2pcf}
\xi^{\rm tot}_{\ell}(s)&=\frac{2\ell + 1}{2} \int_{-1}^{1} \textrm{d}\mu \left [ \xi(s,\mu) \mathcal{L}_{\ell}(\mu)\right ] +BB_{\ell}(s), \nonumber\\ 
BB_{\ell}(s) &= b_{\ell,0} + \frac{ b_{\ell,1}}{s} +  \frac{b_{\ell,2}}{s^2}, 
\end{align}
where $BB_{\ell}(s)$ denotes the broadband contribution to the 2PCF.
\subsubsection{Full-shape modeling}\label{sec:FS modeling}
Even though the phenomenological BAO model introduced above provides an accurate description of the BAO feature both pre- and post-reconstruction, a full-shape analysis necessarily relies on modeling the pre-reconstruction power spectrum. This is because the reconstruction procedure is designed to remove non-linear bulk flows and mode coupling, effectively erasing most of the information related to the non-linear evolution of structure formation.

As a consequence, while reconstruction enhances the BAO signal, it also suppresses the small-scale and mildly non-linear information that is captured in full-shape analyses. For this reason, in this work we model the full shape of pre-reconstruction power spectrum using a perturbation-theory-based approach, the $\mathrm{VDG}_{\infty}$ model \citep{eggemeier2025boostinggalaxyclusteringanalyses}.
This model has been shown to extend the range of scales that can be reliably used in full-shape analyses \citep{eggemeier2025boostinggalaxyclusteringanalyses,Euclid:2026cpu,Euclid:2026yna}.
In brief, we adopt the following galaxy bias expansion \begin{align}\label{Galaxybias}
\delta_g =\,& b_1\,\delta
+ \frac{1}{2} b_2\,\delta^2
+ \gamma_2\,\mathcal{G}_2
+ \gamma_{21}\,\mathcal{G}_{21}
+ \mathrm{stochastic},
\end{align}
 where the bias basis $\{\gamma_2,\gamma_{21}\}$, for the Galileon operators $\mathcal{G}_2$ and $\mathcal{G}_{21}$, was first introduced in \citet{Eggemeier_2020}. 
The parameter $\gamma_{21}$
is not varied independently but is fixed by the coevolution relation \citep{Chan_2012,Saito:2014qha}
\begin{equation}
\gamma_{21}^{\rm coev} = \frac{2}{21}(b_1 - 1) + \frac{6}{7}\gamma_2\, ,
\end{equation}
which relates it to the linear bias $b_1$
 and the tidal bias $\gamma_2$.
 The bias parameters introduced above must be renormalised before computing the galaxy power spectrum \citep{PhysRevD.74.103512,Assassi_2014}, in order to remove the dependence on the cutoff scale and absorb large-scale contributions from higher-order operators into the lower-order bias parameters.
The `stochastic' term in Eq. \eqref{Galaxybias} absorbs the contribution of small-scale perturbations to the galaxy bias relation. Since these short-scale perturbations affect the large-scale galaxy density only through a stochastic contribution \citep{Dekel_1999,Matsubara_1999}, they are not captured by deterministic bias expansion.
Within the $\mathrm{VDG}_{\infty}$ framework, the redshift-space galaxy power spectrum is then given by
\begin{equation}
\label{Psg}
\begin{split}
P(k,\mu) ={}& W_\infty(k,\mu)
\left[ P^{\mathrm{SPT}}(k,\mu) + P_{\mathrm{ctr}}(k,\mu) - \Delta P(k,\mu) \right] \\
& + P^{\mathrm{stoch}}(k,\mu) \, ,
\end{split}
\end{equation}
where $P^{\mathrm{SPT}}(k,\mu)$ denotes the infrared-resummed one-loop redshift-space power spectrum computed in standard perturbation theory \citep{Ivanov_2018}.
The term \begin{equation}
    W^P_\infty(\lambda \equiv \textrm{i} f k \mu) = {\frac{1}{ \sqrt{1-\lambda^2 a_{\rm vir}^2}}}\exp {\left(\frac{\lambda^2\sigma_v^2}{1-\lambda^2 a_{\rm vir}^2}\right)},
\end{equation} is the velocity difference generating function in the large separation limit and the other contributions are
\begin{align}
 &P_{\rm ctr}^{\rm LO}(k,\mu) \equiv -2 \sum_{n=0}^2 c_{2n}\,{\cal L}_{2n}(\mu) \, k^2 \,P_{\rm lin}(k),\nonumber \\
&P_{\rm stoch}(k,\mu) = \frac{1}{\bar{n}}\left(N^P_0 + N^P_{2,0}\,k^2 + N^P_{2,2}\,{\cal L}_2(\mu)\,k^2\right),\ \nonumber \\
&\Delta P(k,\mu) = \lambda^2\,\sigma_v^2\,P_{\rm tree}(k) - \lambda^2 \int{\frac{\mathrm{d}^{3} q}{(2 \pi)^{3}}} \, \, \frac{q_z^2}{q^4} P_{\theta \theta}(q)\,P_{\rm tree}(\mathbf{k} -\mathbf{q}).
\end{align}

The parameter $a_{\mathrm{vir}}$ controls the kurtosis of the pairwise velocity distribution, while $\sigma_v$ is a predicted quantity describing the velocity dispersion due to the large-scale bulk flows \citep{Scoccimarro2004}.

The full-shape modeling in configuration space follows exactly the same procedure described in Sect.~\ref{sec:BAO-template} to map power spectrum multipoles in two-point function multipoles.

\subsubsection{Alcock--Paczynski (AP) distortions}
\label{sec:AP}

In galaxy clustering analysis, converting observed angular separations and redshift differences into comoving distances using an assumed fiducial cosmology that is different from the true one introduces geometrical distortions, both along and perpendicular to the line of sight. These are quantified by the so-called Alcock–Paczynski (AP) parameters  \citep{Alcock1979}. In standard BAO analyses, the cosmological information encoded in the BAO feature is extracted by constraining the AP parameters \citep{Ross2017,Beutler_2016}, $\alpha_{\parallel}$ and $\alpha_\perp$, defined as
\begin{equation}
\label{alphas}
\alpha_{\parallel} =
\frac{H^{\mathrm{fid}}(z)\, r_s^{\mathrm{fid}}(z_d)}
     {H(z)\, r_s(z_d)},
\qquad
\alpha_\perp =
\frac{D_A(z)\, r_s^{\mathrm{fid}}(z_d)}
     {D_A^{\mathrm{fid}}(z)\, r_s(z_d)} .
\end{equation}
Here $H(z)$, $D_A(z)$, and $r_s(z_d)$ denote the Hubble parameter, the comoving angular diameter distance, and the sound horizon at the drag epoch $z_d$, respectively, while the superscript `fid' refers to quantities evaluated in the fiducial cosmology.
The AP distortions affect both the pre- and post-reconstruction power spectrum measurements through anisotropic rescalings of the wave modes.
In particular, the observed parallel and perpendicular components of the wave vector are related to the true ones as
\begin{equation}
\label{wavemodes}
k'_{\parallel} = \frac{k_{\parallel}}{\alpha_{\parallel}},
\qquad
k'_{\perp} = \frac{k_{\perp}}{\alpha_{\perp}} .
\end{equation}

Accordingly, the power spectrum multipoles models for the BAO template fitting and the full shape fitting, must be evaluated using the rescaled variables
\begin{equation}\label{eq:inverse_coords}
k' = \dfrac{k}{\alpha_{\perp}}
\left[ 1 + \mu^2 \left( \dfrac{1}{F^2} - 1 \right) \right]^{1/2} \\ \\[4pt]
\mu' = \dfrac{\mu}{F}
\left[ 1 + \mu^2 \left( \dfrac{1}{F^2} - 1 \right) \right]^{-1/2}, \\ \\[4pt]
\end{equation} where $F = \alpha_{\parallel}/\alpha_{\perp}.$ Thus the power spectrum multipoles are
\begin{equation}\label{Pell_obs}
P_{\ell}(k) =
\left( \dfrac{r^{\mathrm{fid}}_s}{r_s} \right)^3
\dfrac{2\ell + 1}{2\,\alpha_{\perp}^2 \alpha_{\parallel}}
\int_{-1}^{1} \mathrm{d}\mu \,
P(k',\mu')\,\mathcal{L}_{\ell}(\mu),
\end{equation}
where the extra pre factor is needed to take into account the difference of the volume between the assumed cosmology and the true one. Hence, AP distortions allow one to place constraints on $H(z)$ and $D_A(z)$ through the anisotropic clustering signal.
 
Similarly to the previous case, the AP distortions are applied to the anisotropic two-point function through the coordinate transformations
\begin{equation}\label{eq:inverse_coord_2pcf}
\begin{aligned}
s'   &= s\,[\mu^2\alpha_\parallel^2+(1-\mu^2)\alpha_\perp^2]^{1/2}, \\ \\
\mu' &= \mu\,\alpha_\parallel\,[\mu^2\alpha_\parallel^2+(1-\mu^2)\alpha_\perp^2]^{-1/2},
\end{aligned}
\end{equation}
leading then to
\begin{equation}\label{eq:xiell_obs}
\xi_{\ell}(s) =
\dfrac{2\ell + 1}{2}
\int_{-1}^{1} \mathrm{d}\mu \,
\xi(s',\mu')\,\mathcal{L}_{\ell}(\mu).
\end{equation}
As opposed to the power spectrum, the two-point function is a dimensionless quantity, hence no volume pre-factor is required.

In the BAO template fitting, $\alpha_{\parallel}$ 
and $\alpha_{\perp}$ are varied directly as free parameters of 
the model. In the full-shape analysis instead, they are not 
independent parameters but are derived quantities, fully 
determined by the cosmological parameters through Eq.~\eqref{alphas}.
\subsubsection{Survey geometry effects}
\label{sec:mixingmatrix}

The BAO template in Sect.~\ref{sec:BAO-template} and the full-shape model in Sect.~\ref{sec:FS modeling} are defined for ideal volumes with no angular selection, as appropriate for the \textsc{Minerva} boxes. For the ELM catalogues, whose light-cone geometry departs from this configuration, the survey footprint acts as a multiplicative mask on the galaxy density field in configuration space. In Fourier space this multiplication becomes a convolution, coupling different wavemodes and multipoles, and is among the dominant effects affecting power spectrum measurements from real surveys. Following \citet{Wilson_2016,Beutler_2019}, this convolution can be cast into a window mixing matrix, built from the multipoles
of the window power spectrum and computed with the \texttt{convo}
code\footnote{\url{https://gitlab.com/jacoposalvalaggio/convo}}, reducing the
three-dimensional convolution integral to a single matrix multiplication,
\begin{equation}
\label{eq:mixingmatrix}
P_\ell^{\rm obs}(k) = \sum_{\ell'} \int \mathrm{d}k'\, k'^2\, M_{\ell\ell'}(k,k')\, P_{\ell'}(k') \, .
\end{equation}
Hence, the baseline theory models in Sect.~\ref{sec:BAO-template} and Sect.~\ref{sec:FS modeling}  are convolved with the corresponding $M_{\ell\ell'}$ (each redshift bin has a different mixing matrix) before being fitted against the ELM measurements. Because the window enters as a direct product on $\xi_\ell(s)$, its relevance in the theoretical modeling is comparatively mild, unlike the significant mode-coupling it induces in Fourier space; we therefore restrict the present analysis to the power spectrum, leaving the modeling and fitting pipeline described above otherwise unchanged.

\subsection{Analytical models of covariances}
\label{sec:cov}

\begin{figure}
\centering
\includegraphics[width=\columnwidth, trim={80 10 40 0},clip=true]{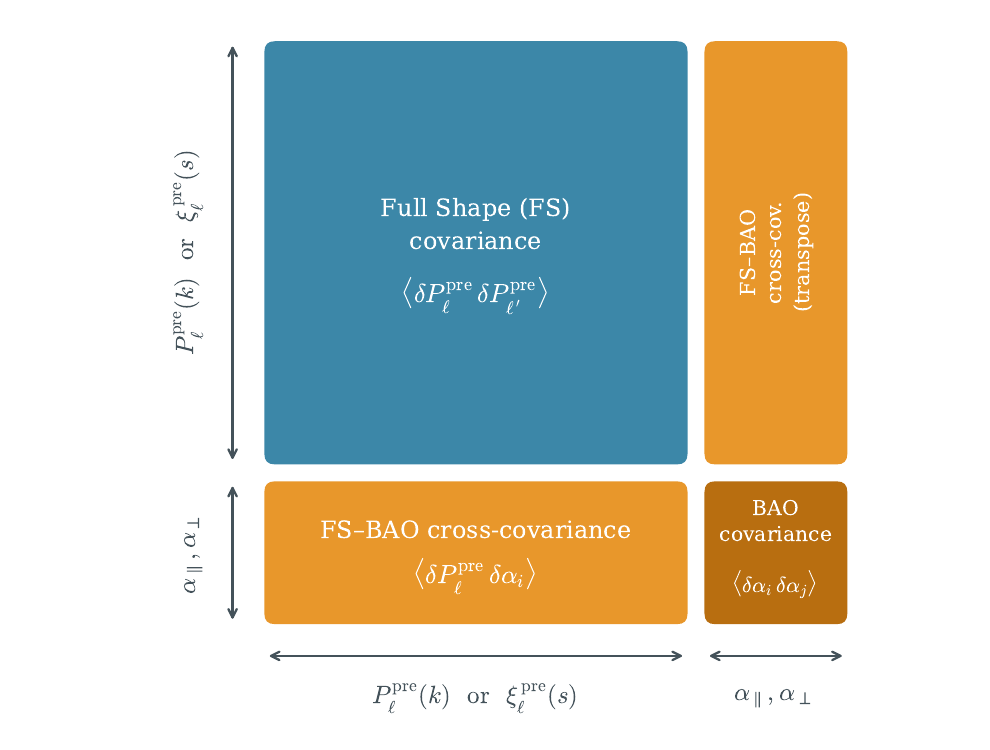}
\caption{Schematic illustration of the block structure of the covariance matrix for the joint FS+BAO analysis. The diagonal blocks contain the full-shape auto-covariance of the pre-reconstruction multipoles (blue) and the BAO covariance (brown), by which we mean the covariance of the post-reconstruction AP parameters. The off-diagonal blocks contain the cross-covariance between the pre-reconstruction multipoles and the AP parameters (orange).}
\label{fig:block-cov}
\end{figure}

In this section, we present the analytical covariance framework developed in this paper. 
We consider two types of data-vectors. On the one hand the full pre-reconstruction two-point measurement (either $P_\ell$ or $\xi_\ell$), leading to the full-shape analysis. On the other hand compressed variables in the form of AP parameters $(\alpha_{\parallel},\alpha_{\perp})$, that are derived from post-reconstruction two-point measurements, in the BAO analysis. Figure ~\ref{fig:block-cov} shows the complete covariance required for FS+BAO analysis, with its three distinctive blocks. In this paper, we derive an analytical model for the `FS--BAO cross-covariance' between pre-reconstruction clustering observables and post-reconstruction BAO information compressed into the AP parameters. The same framework delivers an estimate for the `BAO covariance' block among AP parameters. Finally the `FS covariance' is obtained with the analytical prescription of \citet{Grieb2016} or \citet{CamachoQuevedo_inprep}. Note that the same prescriptions can be used to model the covariance of post-reconstruction two-point measurements, which is required to derive the compressed variables in the BAO analysis. 

\subsubsection{BAO-FS cross covariance and BAO covariance}
\label{sec:cross-cov}

Our starting point is the framework of \citet{Philcox_2020}, where the cross covariance is obtained through first-order error propagation from the BAO covariance itself, but adopting a number of simplifying assumptions. These include a reduced parameter dependence and ignoring the anisotropic dependence of the two-point functions. Many of these limitations are explicitly pointed out by \citet{Philcox_2020} itself, that consider their estimate a first rough calculation. Here we address them and generalize the approach in several ways, that we discuss below.

The cross covariance of the pre-reconstruction power spectrum with the AP parameters post-reconstruction is,
\begin{equation}
    \label{crosscovPlalphapara}
    \mathrm{Cov}\!\left[P_{\ell}^{\text{pre-rec}}(k),\alpha_{i,\text{rec}}\right]= \langle \delta P^{\text{pre-rec}}_{\ell}(k) \ \delta \alpha_{i,\text{rec}}\rangle \quad i\in\{\parallel,\perp\},\end{equation}
where $\delta$ denotes fluctuations around the best-fit point in parameter space. Next, one notes that $P^{\text{pre-rec}}_{\ell}(k)$ depends on $\alpha_{i,\text{rec}}$ only through the reconstructed multipoles $\{P^{\text{rec}}_{\ell}(k)\}_{\ell=0,2,4}$. Thus, the above expression can be written as
\begin{equation}
    \label{eq:crosscovPlalphapara_withjacob}
    \langle \delta P^{\text{pre-rec}}_{\ell}(k) \ \delta \alpha_{i,\text{rec}}\rangle= \sum_{\ell'=0,2,4}\frac{\partial P^{\text{pre-rec}}_{\ell}(k)}{\partial P^{\text{rec}}_{\ell'}(k)} \langle \delta P^{\text{rec}}_{\ell'}(k) \  \delta \alpha_{i,\text{rec}}\rangle.\end{equation}

To model the FS-BAO cross-covariance consistently, we consider the reconstructed power spectrum in its full parameter space. Degeneracies among these parameters affect the inferred error distribution, e.g. when marginalizing over them  while extracting the AP information. Therefore, the cross-covariance must be obtained by propagating the full multi-parameter covariance. In particular, the power spectrum BAO template depends on both cosmological ($\alpha_{i,\text{rec}}$) and nuisance parameters, 
\begin{equation}
\vec{\theta}_{\text{rec}}=\{\alpha_{\perp,\text{rec}},\alpha_{\parallel,\text{rec}},f,b_{1},\Sigma_{\perp},\Sigma_{\parallel},\Sigma_s,a_{\ell,i}\}, 
\label{eq:theta}
\end{equation}
with $i=1,\dots,6$ and $\ell=0,2,4$. 
The total variation of the reconstructed power spectrum multipole can be written as 
\begin{align} \label{totaldertheo}
\delta P^{\text{rec}}_{\ell'}(k) = \sum_m\frac{\partial P_{\ell'}^{\text{rec}}(k)}{\partial \theta_{m,\text{rec}}}\,
\delta \theta_{m,\text{rec}}.
\end{align} 
Replacing this quantity into Eq.~\eqref{eq:crosscovPlalphapara_withjacob}, we obtain that the cross-covariance can be approximated by
\begin{equation}\label{Cross_Cov2}
\mathrm{Cov}\!\left[P_{\ell}^{\text{pre-rec}}(k),\alpha_i\right]
\simeq
\sum_{\ell',m}
\frac{\partial P_{\ell}^{\text{pre-rec}}(k)}{\partial P_{\ell'}^{\text{rec}}(k)}\,
\frac{\partial P_{\ell'}^{\text{rec}}(k)}{\partial \theta_{m,\text{rec}}}\,
\mathrm{Cov}\!\left[\theta_{m,\text{rec}},\alpha_{i,\text{rec}}\right],
\end{equation}
where $\theta_{m,\text{rec}}$ spans the full parameter set in Eq.~\eqref{eq:theta}.

There are three distinct terms in Eq.~\eqref{Cross_Cov2}. The derivatives of the reconstructed power spectrum model with respect to the model parameters are fully computed in Appendix \ref{derivativePk}. In \citet{Philcox_2020}, only the dependence on $\alpha$ is considered and only
through the wiggle component of the power spectrum.

The Jacobian is derived in Appendix~\ref{app:jacobian} and takes the form 
\begin{equation}\label{Jacobian}
\frac{\partial P_\ell^{\text{pre-rec}}(k)}{\partial P_{\ell'}^{\text{rec}}(k)} = \frac{2\ell+1}{2}\int_{-1}^{1} \textrm{d}\mu\, R(\mu,k)\,\mathcal{L}_{\ell}(\mu)\,\mathcal{L}_{\ell'}(\mu)\,\mathrm{e}^{\frac{-k^2\Delta\Sigma^2(\mu)}{2}},
\end{equation}
with
\begin{align}
&R(\mu,k) = \frac{\left(b_{1,\text{pre-rec}} + f_{\text{pre-rec}}\mu^2\right)^2}
     {\left(b_{1,\text{rec}} + f_{\text{rec}}\mu^2\right)^2}\,
\frac{\left(1 + \frac{k^2\mu^2\Sigma_{s,\text{rec}}^2}{2}\right)^{2}}
     {\left(1 + \frac{k^2\mu^2\Sigma_{s,\text{pre-rec}}^2}{2}\right)^{2}}, \\  &\text{and} \nonumber \\ 
&\Delta\Sigma^2(\mu) \equiv \mu^2\!\left(\Sigma_{\parallel,\text{pre-rec}}^2 - \Sigma_{\parallel,\text{rec}}^2\right) + (1-\mu^2)\!\left(\Sigma_{\perp,\text{pre-rec}}^2 - \Sigma_{\perp,\text{rec}}^2\right),
\end{align}
where the subscripts ``pre-rec'' and ``rec'' indicate that the corresponding parameters are evaluated at the best-fit of the pre- and post-reconstruction BAO analysis, respectively. Since reconstruction reduces the BAO damping, $\Delta\Sigma^{2}(\mu)>0$ and
the Jacobian is exponentially suppressed at large $k$, so that the FS--BAO
cross-covariance vanishes on small scales.
In \citet{Philcox_2020} the Jacobian is instead approximated as a simple unit matrix. In addition, the $\mu$ dependence of $P_\ell$ is not accounted for. 

To evaluate the mixed covariance term $\mathrm{Cov}[\theta_{m,\text{rec}},\alpha_{i,\text{rec}}]$ in Eq.~\eqref{Cross_Cov2}, we compute the Fisher matrix of the reconstructed power spectrum assuming a Gaussian likelihood,
\begin{equation}
    \mathcal{F}_{\alpha \beta} =\frac{1}{2}\frac{\partial^{2} \chi^{2}}{\partial \theta_{\alpha} \partial \theta_{\beta}} , \qquad {\rm with}\ \theta_{\alpha}, \theta_{\beta} \in \vec{\theta}_{\rm rec},
\end{equation}
with
\begin{equation*}
\begin{split}
\chi^{2}= \sum_{\ell, \ell'}^{0,2,4} \sum_{i,j} & \left[P^{\text{rec}}_{\ell}(k_{i})-\hat{P}^{\text{rec}}_{\ell}(k_{i})\right] [\mathrm{Cov}^{-1}]_{\ell\ell'}(k_{i},k_{j}) \\
& \times \left[P^{\text{rec}}_{\ell'}(k_{j})-\hat{P}^{\text{rec}}_{\ell'}(k_{j})\right],
\end{split}
\end{equation*}
where $\hat{P}^{\text{rec}}_{\ell}(k)$ is the measurement of the reconstructed power spectrum multipole, $P^{\text{rec}}_{\ell}(k)$ the BAO template in Eq.~\eqref{Ptotale}, and $[\mathrm{Cov}^{-1}]_{\ell\ell'}(k_{i},k_{j})$ denotes a generic element of the inverse of the full power spectra covariance matrix, that we will  discuss in Sect.~\ref{sec:fs-cov}. Assuming that second-order derivatives vanish, the Fisher matrix simplifies to \begin{equation}\label{eq:Fisher}
    \mathcal{F}_{\alpha \beta}=\sum_{\ell, \ell'}^{0,2,4} \sum_{i,j} \frac{\partial P^{\text{rec}}_{\ell}(k_{i})}{\partial \theta_{\alpha,{\text{rec}}} } \ \ [\mathrm{Cov}^{-1}]_{\ell\ell'}(k_{i},k_{j}) \ \frac{\partial P^{\text{rec}}_{\ell'}(k_{j})}{\partial \theta_{\beta,{\text{rec}}}}.
\end{equation}
Next, we replace in Eq. ~\eqref{eq:Fisher} the derivatives of the reconstructed power spectrum model, computed in Appendix \ref{derivativePk}, evaluated at the best-fit of the BAO analysis. The parameter covariance matrix is then
obtained as, 
\begin{equation}\label{paramcovmatr}
\mathrm{Cov}[\theta_{\alpha,\text{rec}},\theta_{\beta,\text{rec}}] = \bigl[ \mathcal{F}^{-1}\bigr]_{\theta_{\alpha,\text{rec}},\theta_{\beta,\text{rec}}}.
\end{equation}
Combining the above equation with Eq.~\eqref{Cross_Cov2}, we arrive to the final expression for the FS--BAO cross-covariance:
\begin{equation}\label{eq:Cross_Cov_Fisher}
\mathrm{Cov}\!\left[P_{\ell}^{\text{pre-rec}}(k),\alpha_{i,\text{rec}}\right]
\simeq
\sum_{\ell',m}
\frac{\partial P_{\ell}^{\text{pre-rec}}(k)}{\partial P_{\ell'}^{\text{rec}}(k)}\,
\frac{\partial P_{\ell'}^{\text{rec}}(k)}{\partial \theta_{m,\text{rec}}}\,
\bigl[\mathcal{F}^{-1}\bigr]_{\theta_{m,\text{rec}},\alpha_{i,\text{rec}}}
\end{equation}
The BAO covariance in Fig.~\ref{fig:block-cov}, i.e. the AP parameters block, can be calculated from Eq. ~\eqref{paramcovmatr} by taking the $2\times2$ sub-block corresponding to $(\alpha_\perp, \alpha_\parallel)$,
\begin{equation}
\label{eq:bao-cov}
\mathrm{Cov}[\alpha_{i,\text{rec}},\alpha_{j,\text{rec}}] = \bigl[ \mathcal{F}^{-1}\bigr]_{\alpha_{i,\text{rec}},\alpha_{j,\text{rec}}}.
\end{equation}
The same framework can be straightforwardly extended to  configuration space. Except for the derivatives with respect  to $\alpha_{\parallel, \perp}$ (computed in Eq.~\eqref{derivalphaparaxi}), all the other derivatives are just the Hankel transform of the corresponding power spectrum derivatives\footnote{The broadband terms appear linearly in the model, so their derivatives are again straightforward.}. This allows us to construct also the 2PCF Fisher matrix 
$\mathcal{F}_{\theta_\gamma \theta_\eta}(\xi)$. 

Unlike the Fourier-space Jacobian of Eq.~\eqref{Jacobian}, where we can apply a pointwise relation, its configuration-space counterpart couples different separation bins, therefore we need to maintain the dependence on different separations:
\begin{equation}\label{eq:Kell}
\frac{\partial\xi_\ell^{\text{pre-rec}}(s)}
     {\partial\xi_{\ell'}^{\text{rec}}(s')}
= \frac{2\,{s'}^2}{\pi}\, i^{\,\ell-\ell'} \int_0^\infty \textrm{d}k\,k^2\,
  j_\ell(ks)\,g_{\ell\ell'}(k)\,j_{\ell'}(ks')\,,
\end{equation}
where $g_{\ell\ell'}(k)\equiv \frac{\partial P_{\ell}^{\text{pre-rec}}(k)}{\partial P_{\ell'}^{\text{rec}}(k)}$ has been defined in Eq.~\eqref{Jacobian}.
The cross-covariance between the pre-reconstruction 2PCF and the AP parameters therefore generalizes to
\begin{eqnarray}
\mathrm{Cov}\!\left[\xi_{\ell}^{\text{pre-rec}}(s),\alpha_{i}\right]
= & \nonumber \\  \sum_{\ell',m} & \int \mathrm{d}s'\,
\frac{\partial\xi_\ell^{\text{pre-rec}}(s)}{\partial\xi_{\ell'}^{\text{rec}}(s')}\,
\frac{\partial\xi_{\ell'}^{\text{rec}}(s')}{\partial\theta_{m,\text{rec}}}\,
\bigl[\mathcal{F}(\xi)^{-1}\bigr]_{\theta_{m,\text{rec}},\alpha_{i,\text{rec}}}
\label{crosscovxilalphapara}
\end{eqnarray}
A detailed derivation is given in Appendix~\ref{app:jacobian}. The BAO covariance block in configuration space is obtained exactly in the same way as the Fourier space case.

For non-trivial geometries, as in our case the ELM, the same expressions apply unchanged. Since the window mixing matrix acts linearly on the power spectrum multipoles, it commutes with the derivatives entering the Fisher propagation of Eq.~\eqref{eq:Cross_Cov_Fisher}, and the templates are simply replaced by their convolved counterparts of Sect.~\ref{sec:mixingmatrix}. The BAO covariance block is obtained analogously.

\subsubsection{Full shape (FS) covariance}
\label{sec:fs-cov}

For the full power spectrum covariance, that we need either to derive AP parameters or for full-shape analyses, we adopt the analytical prescription of \citet{Grieb2016}. The covariance between two power-spectrum multipoles, $P_{\ell_1}$ and $P_{\ell_2}$, evaluated at the wave vectors $k_{i}$ and $k_{j}$, is given by 
\begin{equation}
  \label{eq:data.Pcov}
  \begin{split}
&\mathrm{Cov}\left[P_{\ell_1}(k_i),\,P_{\ell_2}(k_j)\right]= \frac{2 \, (2 \pi)^4}{V_{k_i}^2} \delta_{ij} \int_{k_i-\Delta k/2}^{k_i+\Delta k/2} \mathrm{d}k  \ \sigma^2_{\ell_1\ell_2}(k) \, k^2 \,.
  \end{split} 
\end{equation} where $V_{k_i}$\footnote{Here $V_{k_i} = 4 \pi\, [(k_i + \Delta k/2)^3 - (k_i - \Delta k/2)^3] \,/\, 3$ } is the volume of a  shell in k-space.
The integrand in the previous expression is then 
\begin{multline}
 \label{eq:ps_cov_ell_ell_in_ps_ell}
 \sigma^2_{\ell_1\ell_2}(k) = \frac{2 \, (2 \ell_1 + 1) \, (2 \ell_2 + 1)}{V_{\rm S}} \sum_{\ell_3=0}^\infty \sum_{\ell_4=0}^{\ell_3} W_{\ell_1\ell_2\ell_3\ell_4}^P (\ell_3-\ell_4) \\ 
 \times \left[ P_{\ell_4}(k) + \frac{1}{\bar n} \delta_{\ell_4 0} \right] \left[ P_{\ell_3 - \ell_4}(k) + \frac{1}{\bar n} \delta_{(\ell_4 - \ell_3) 0} \right],
\end{multline}
where, in our case, $V_{\rm S}$ is the volume of the box, $\delta$ is the Kronecker delta and $W^P_{\ell_1 \ell_2 \ell_3 \ell_4}$ can be expressed as a product of Wigner-$3j$ symbols
\begin{equation}
  \label{eq:data.Cl1l2l3l4}
  W^P_{\ell_1 \ell_2 \ell_3 \ell_4} = \sum_{\substack{\ell = \max{\{|\ell_1 - \ell_2|,} \\ |\ell_3 - \ell_4|\} }}^{\min{\{\ell_1 + \ell_2,\\ \ell_3 + \ell_4}\}}
  \left(
    \begin{matrix}
      \ell_1 & \ell_2 & \ell \\
      0 & 0 & 0 
    \end{matrix}
  \right)^2
  \left(
    \begin{matrix}
      \ell_3 & \ell_4 & \ell \\
      0 & 0 & 0 
    \end{matrix}
  \right)^2\,.
\end{equation}
and for practical reasons the series is truncated when $\ell_3 + \ell_4 > 4.$
In practice, the model entering Eq.~\eqref{eq:ps_cov_ell_ell_in_ps_ell} depends on the analysis setup: for BAO-template fits we use the model of Sect.~\ref{sec:BAO-template}, while for full-shape analyses we use the model of Sect.~\ref{sec:FS modeling}.
The covariance of the 2PCF multipoles at the separations $s_{i}$ and $s_{j}$ relies as well on the Gaussian predictions and is given by: 
\begin{equation}
\label{eq:xil_cov}
\mathrm{Cov}\left[\xi_{\ell_1}(s_i),\,\xi_{\ell_2}(s_j)\right]
=\frac{\mathrm{i}^{\,\ell_1+\ell_2}}{2\pi^2}
\int_{0}^{\infty} \textrm{d} k\, k^2\,\sigma^2_{\ell_1\ell_2}(k)\,
\bar{\jmath}_{\ell_1}(k s_i)\,\bar{\jmath}_{\ell_2}(k s_j)\,
\end{equation}
where $\bar{\jmath}_\ell(ks)$ is the bin-averaged spherical Bessel function over a top-hat bin in $s$.

For the practical construction of the covariance in Eq.~\eqref{eq:ps_cov_ell_ell_in_ps_ell} required to derive the AP parameters (i.e. the BAO analysis) we first fix the model parameters $b_1$, $f$, $\Sigma_\parallel$, and $\Sigma_\perp$ to theoretically motivated values, namely those predicted by the halo model \citep{Seljak_2000}, linear growth theory, and the Zel'dovich approximation, respectively. This enables a first BAO analysis using the mean power spectra of the mocks (or 2PCF) pre- or post-reconstruction. These values only serve as the starting point of an iterative procedure, in which the nuisance parameters are refitted two or three times until convergence. The resulting best-fit values are then used to evaluate the final FS--BAO cross-covariance in Eq.~\eqref{eq:Cross_Cov_Fisher} or the BAO covariance in Eq.~\eqref{eq:bao-cov}. A similar procedure is implemented for the covariance of the full-shape analysis. 

For non-trivial geometries, as in our case the ELM, the Gaussian covariance approximation of Eq.~\eqref{eq:ps_cov_ell_ell_in_ps_ell}, does not hold anymore given all the mode-mixing effects arising from the survey geometry. In this case
we rely on an implementation of the formalism of \citet{Wadekar_2020}, which
includes both the effects of the survey window and the connected
non-Gaussian contribution, and which will also be adopted in
\citet{CamachoQuevedo_inprep}.
\section{Parameter Inference}
\label{sec:Cosmological Inference}

In this section we consider two inference setups. One to perform BAO-only fits to the post-reconstruction clustering signal in order to extract the AP parameters $(\alpha_\parallel,\alpha_\perp)$ from each individual realisation or redshift bin. Another one to use these compressed BAO measurements in a joint full-shape (FS) + BAO cosmological analysis. The goals are twofold: (i) to validate the analytical cross-covariance against numerical estimates at the level of cosmological parameter constraints, and (ii) to assess the impact of neglecting the cross-covariance term in joint FS+BAO analyses.

Both analyses are described within the same Gaussian-likelihood framework,
\begin{align}\label{eq:gausslike}
    \ln {\mathcal L}\equiv &-\frac12\chi^2=\nonumber \\
      & -\frac12\sum_{\ell,\ell'}\sum_{k_i,k_j}^{\kmax}\delta X_ {\ell,i}\,[\mathrm{Cov}^{-1}]_{\ell\ell'}(k_i,k_j)\,\delta X_{\ell',j}\,,
\end{align}
where $\delta X_{\ell,i}$ denotes the difference between the measured and modeled data-vector components, and $[\mathrm{Cov}^{-1}]_{\ell\ell'}(k_i,k_j)$ is a generic element of the inverse covariance matrix. The two setups differ in the definition of the data vector, in the covariance matrix entering the likelihood, and in the parameter space over which the model is sampled. 
Finally, both inference setups are applied to the \textsc{Minerva} simulations (single redshift bin) and to the ELM ones (multiple redshift bin). Further choices are detailed in the following two subsections.

\subsection{BAO-only analysis}
\label{sec:inference-bao-analysis}

In the BAO-only analysis, the data vector is given by the reconstructed clustering multipoles, modeled by the templates introduced in Eqs.~\eqref{Ptotale} and \eqref{BB:2pcf}. 
In Fourier space we define $\delta X_{\ell,i}\equiv \hat{P}^{\text{rec},\rm data}_{\ell}(k_i)-P^{\text{rec}}_{\ell}(k_i)$, while in configuration space we use $\delta X_{\ell,i}\equiv \hat{\xi}^{\text{rec},\rm data}_{\ell}(s_i)-\xi^{\text{rec}}_{\ell}(s_i)$. In both cases, $[\mathrm{Cov}^{-1}]_{\ell\ell'}(k_i,k_j)$ denotes a generic element of the inverse covariance matrix of the full data vector obtained by combining the three multipoles. The theoretical fitting templates in both Fourier and configuration space are produced with the \texttt{BAOFit}\footnote{\url{https://gitlab.com/esarpa1/BAOFit}} code. The analytical covariance in Fourier space uses the prescription introduced in Sect.~\ref{sec:fs-cov}. The analytical multipole covariance in configuration space, Eq.~\eqref{eq:xil_cov}, is computed with the \texttt{BeXiCov}\footnote{\url{https://github.com/esarpa/BeXiCov}} code.

The posterior distribution is sampled with the nested-sampling algorithm implemented in the \texttt{Nautilus}\footnote{\url{https://nautilus-sampler.readthedocs.io/en/latest/index.html}} package \citep{nautilus}. We adopt the default settings with $n_{\rm live}=2000$ live points.

The priors adopted in this analysis are listed in Table~\ref{tab:priors}. The maximum wavenumber used in the Fourier space analysis is $k_{\rm max} = 0.35\,h\,\mathrm{Mpc}^{-1}$, while in configuration space we adopt the range $[s_{\mathrm{min}},s_{\mathrm{max}}]=[50,150]\,h^{-1}\,\mathrm{Mpc}$ (same for all multipoles).

The broadband parameters $a_{\ell,i}$ of Eq.~\eqref{Ptotale} are normalized by the linear power spectrum at a reference scale $k_{\rm ref}$ before applying the Gaussian prior, while the 2PCF broadband parameters $b_{\ell,i}$ of Eq.~\eqref{BB:2pcf} are normalized by the two-point correlation function at a reference separation $s_{\rm ref}$.

Given the large number of measurements and the relatively extended parameter space, we analytically marginalize over the broadband parameters introduced in Eqs.~\eqref{Ptotale} and \eqref{BB:2pcf}. This procedure, already adopted in several previous works \citep{Carrilho_2023,Ruiz_Zapatero_2023}, significantly speeds up the sampling while preserving cosmological parameters constraints.

Since preliminary fits shows $\Sigma_s \approx 0$, indicating a negligible impact on the results, we remove it from the parameter space.

\begin{table}[ht]
\centering
\caption{Priors on the parameters of the BAO template analysis.}
\label{tab:priors}
\renewcommand{\arraystretch}{1.3}
\begin{tabular}{|c|c|}
\hline
Parameter & Prior \\
\hline
$\alpha_{\parallel},\, \alpha_{\perp}$ & $\mathcal{U}[0.8,1.2]$ \\
$f$ & $\mathcal{U}[0,2]$ \\
$b_{1}$ & $\mathcal{U}[0,5]$ \\
$\Sigma_{\parallel},\, \Sigma_{\perp}$ & $\mathcal{U}[0,20]$ \\
$a_{\ell,i}$ & $\mathcal{N}(0,20^2)$ \\
$b_{\ell,i}$ & $\mathcal{N}(0,20^2)$ \\
\hline
\end{tabular}
\tablefoot{$\mathcal{U}[a,b]$ denotes a uniform distribution between $a$ and $b$, and $\mathcal{N}(\mu,\sigma^2)$ a Gaussian distribution with mean $\mu$ and variance $\sigma^2$.}
\end{table}

The BAO-only analysis yield distributions of measured $(\alpha_\perp,\alpha_\parallel)$ AP parameters, each taken as the maximum a posteriori (MAP) values from the \texttt{Nautilus} chains.

\subsection{FS+BAO joint analysis}\label{sec:joint_spec}

In the joint FS+BAO analysis, the data vector is given by the pre-reconstruction full-shape multipoles together with the post-reconstruction AP parameters.  Explicitly, the data vector is defined as (excluding the hexadecapole, for concreteness) 
\begin{equation}
\vec{X} =
\left\{
P^{\text{pre-rec}}_{0}(k_1), \ldots, P^{\text{pre-rec}}_{2}(k_{N_{\mathrm{bin}}}),
\alpha_{\parallel,\text{rec}}, \alpha_{\perp,\text{rec}}
\right\},
\end{equation}
where the values of $\alpha_{\parallel,\text{rec}}$ and $\alpha_{\perp,\text{rec}}$ are taken to be the mean of the MAP values obtained from the BAO-only fits. 

The full-shape component is modeled as described in Sect.~\ref{sec:FS modeling}, while the parameters $(\alpha_{\parallel},\alpha_{\perp})$ are defined in Eq.~\eqref{alphas}, with the sound horizon at the drag epoch computed using the fitting formula \citep{Adame_2025,Brieden_2023}
\begin{equation}
r_d = 147.05 \, \left ( \frac{\omega_m}{0.1432}\right )^{-0.23} 
\left(\frac{N_{\rm eff}}{3.046}\right)^{-0.10}
\left(\frac{\omega_b}{0.02236}\right )^{-0.13}\, \mathrm{Mpc},
\end{equation}
with $\omega_m=\omega_c+\omega_b$, $\omega_i\equiv\Omega_i h^2$
denotes physical densities, \ and $N_{\rm eff}$ the number of effective neutrinos. The `fiducial' cosmology entering Eq.~\eqref{alphas} is the one of the corresponding simulation, see Table~\ref{tab:cosmology}.

The covariance matrix of dimension
$(2N_{\mathrm{bin}}+2)\times(2N_{\mathrm{bin}}+2)$ for the joint data vector includes the FS auto-covariance, the BAO covariance block, and the corresponding FS--BAO cross-covariance, following the prescriptions introduced in Sect.~3.2.
In this case the sums in Eq.~\eqref{eq:gausslike} run over all elements of
$\vec{X}$, including $\alpha_{\parallel,\text{rec}}$ and $\alpha_{\perp,\text{rec}}$.
The full joint likelihood analysis is performed using the \texttt{COMET}\footnote{\url{https://comet-emu.readthedocs.io/en/latest/index.html}} code \citep{Eggemeier:2022anw,pezzotta2025extendingevolutionmappingmassive}.
The posterior distribution sampling is again performed with the \texttt{Nautilus} sampler, using $n_{\rm live}=3000$ live points to ensure an accurate exploration of the posterior distribution. With our baseline prior choices, the $w$CDM analysis is affected by prior
volume effects. These are common in galaxy clustering analyses, particularly in extended cosmological models with weakly constrained nuisance parameters \citep{Carrilho_2023}. Degeneracies between cosmological and nuisance parameters can lead to non-Gaussian and extended posterior distributions. Marginalising over these parameters effectively weights regions of parameter space according to their available volume, potentially shifting the peak of the marginalised posterior away from the maximum a posteriori of the joint distribution.

In order to mitigate prior volume effects we adopt the
(TCM) reparametrisation based on \citet{Tsedrik:2025hmj} but follow the
prescription of \citet{Pezzotta:2026oxj} where the nuisance parameters are rescaled by powers of $\sigma_{12}$
\citep{Sanchez:2020vvb,Sanchez:2021plj} and of the AP parameters.
This brings the maximum a posteriori and the peak of the marginalised posterior
into closer agreement, allowing the impact of the cross-covariance to be
assessed in a well-behaved setup.
The same parametrisation is adopted both with and without the
cross-covariance, so that the comparison presented below is unaffected by
this choice.

\begin{table}[ht]
\centering
\caption{Priors on the parameters employed in the FS+BAO joint analysis.}
\label{tab:priors2}
\smallskip
\renewcommand{\arraystretch}{1.3}
\begin{tabular}{|c|c|}
\hline
 Parameter & Prior \\
\hline
   $h$ & $\mathcal{U}[0.6,0.8]$ \\
   $A_{\rm s}$ & $\mathcal{U}[0.85,3.1]$ \\
   $\omega_{\rm c}$ & $\mathcal{U}[0.085,0.15]$ \\
   $n_{\rm s}$ & $\mathcal{N}(n_{\rm s}^{\rm fid},0.042^2)$ \\
   $\omega_{\rm b}$ & $\mathcal{N}(\omega_{\rm b}^{\rm fid}, 0.00055^2)$ \\
   $w$ & $\mathcal{U}[-2.5,1.0]$ \\
\hline
   $b_{1}$ & $\mathcal{U}[0,5]$ \\
   $b_{2}$ & $\mathcal{U}[-5,5]$ \\
   $\gamma_{2}$ & $\mathcal{U}[-4,4]$ \\
   $\gamma_{21}$ & Co-evolution \\
   $c_{0,2}$ & $\mathcal{N}(0,500^2)$ \\
   $N_{0}$ (Fourier only) & $\mathcal{N}(0,2^2)$ \\
   $N_{20}$ (Fourier only) & $\mathcal{N}(0,500^2)$ \\
   $a_{\mathrm{vir}}$ & $\mathcal{U}[0,20]$ \\
\hline
\end{tabular}
\tablefoot{Notation as in Table~\ref{tab:priors}. The upper block lists the
cosmological parameters, the lower block the nuisance parameters of the FS model.
The superscript `fid' denotes the fiducial value of the corresponding simulation
suite, listed in Table~\ref{tab:cosmology}. The prior on $\omega_{\rm b}$ is the
BBN prior of \citet{schöneberg20262024bbnbaryonabundance}, while the prior on
$n_{\rm s}$ corresponds to ten times the \textit{Planck} uncertainty
\citep{Planck2020}. We additionally fix $N_{\rm eff}=3.046$. For the ELM
catalogues, the same nuisance parameters and priors are used independently in
each of the four redshift bins.}

\end{table}

We sample over the cosmological parameters $\{h, A_s, \omega_c, \omega_b, n_s\}$ and the full set of nuisance parameters entering the full-shape model with priors described in Table~\ref{tab:priors2}. Parameters that enter linearly in the theoretical description are marginalized over analytically. 
In FS modeling, we adopt $k_{\rm max}=[0.35, 0.3]\,h\,\mathrm{Mpc}^{-1}$ for the monopole and quadrupole spectra, respectively, while $k_{\rm min}$ corresponds to the first
$k$-bin of the measurements (Sect.~\ref{sec:Simulations and Clustering Measurements}). In configuration space we adopt the range $[s_{\mathrm{min}},s_{\mathrm{max}}]=[40,160]\,h^{-1}\,\mathrm{Mpc}$.

For the ELM catalogues, we first perform a BAO-only analysis in each tomographic bin and mock, to measure the AP parameters. Then a joint FS+BAO analysis putting together the data-vectors of the four redshift bins. In this case, the total log-likelihood is defined as the sum of independent per-bin contributions\footnote{The bins are treated as statistically independent, so that no cross-bin covariance enters the total likelihood.},
\begin{equation}\label{eq:comblike}
\ln\mathcal{L}_{\rm tot} = \sum_{z=1}^{4} \ln\mathcal{L}_z\,,
\end{equation}
where each $\mathcal{L}_z$ takes the form of Eq.~\eqref{eq:gausslike}. The cosmological parameters are shared across all 
four redshift bins, while the bias and nuisance parameters are 
sampled independently for each bin.

\section{Results}\label{sec:results}
\subsection{Validation of analytical covariances}\label{sec:validation}

In this section we compare our analytical predictions for the BAO covariance and the
FS--BAO cross-covariance with numerical estimates from the simulations. We first consider the case of a box geometry at a single redshift using the \textsc{Minerva} simulations, both in Fourier and configuration space, as benchmark. We then discuss the multiple redshift bins configuration, with a $30^\circ$-radius circular aperture cone geometry, in the light-cone, with the ELM catalogs as benchmark.

\subsubsection{\textsc{Minerva}: Fourier Space}\label{sec:results_Minerva_Fourierspace}

We first validate the theoretical prediction of the AP parameter uncertainties and their correlation. We calibrate the analytical covariance using all 300 available realizations as follows. We compute the mean power spectrum multipoles from the corresponding set of realizations and perform a template fit to extract the best-fit values of the AP parameters, along with the nuisance parameters entering the model of Eq.~\eqref{Ptotale}. Using these best-fit values we then evaluate the Fisher matrix, obtaining an estimate of the BAO covariance. 

\begin{figure}[htbp!]
    \centering
\includegraphics[width=\columnwidth]{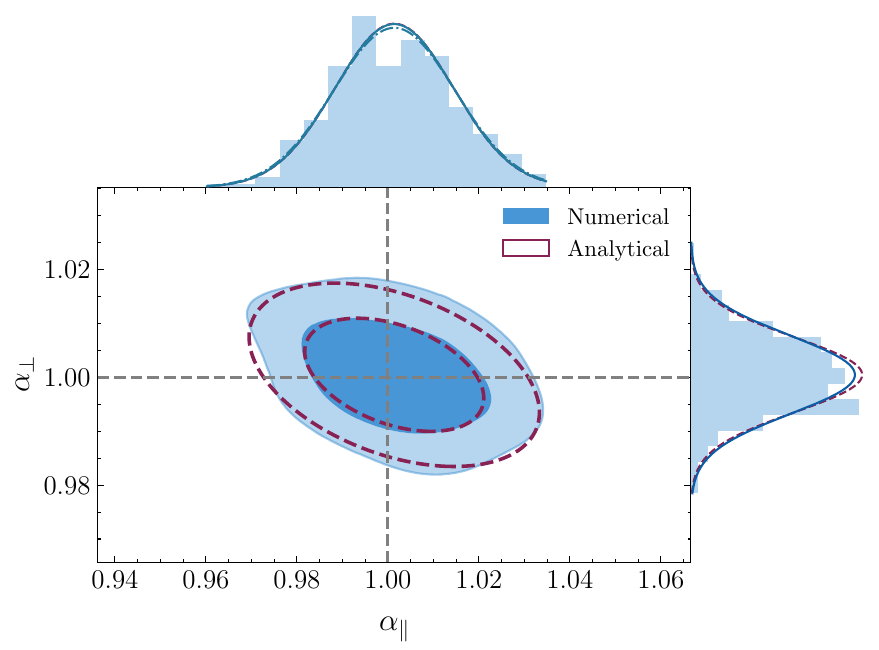}
\caption{Two-dimensional kernel density estimate (KDE) of the distribution of best-fit $\alpha_{\parallel}$ and $\alpha_{\perp}$ values from the 300 \textsc{Minerva} realisations. The dashed curves in the central
panel are the $68\%$ and $95\%$ confidence ellipses derived from the
analytical BAO covariance, Eq.~\eqref{paramcovmatr}, centred on the mean
of the same values. The side panels show the marginalised one-dimensional
histograms, together with the Gaussian distributions predicted by the diagonal
elements of that same covariance block.}
   \label{fig:Alpha2Dcenteredellpises} 
\end{figure}

In Fig.~\ref{fig:Alpha2Dcenteredellpises} we show the two-dimensional
distribution of the recovered values of $\alpha_{\parallel}$ and
$\alpha_{\perp}$\footnote{The density is estimated with \texttt{GetDist} \citep{Lewis:2019xzd},
using a Gaussian kernel of width $0.6$ times the sample standard deviation in
each parameter. This is used for visualisation only: all the quantities
quoted in the text are computed directly from the individual best-fit values.}, together with the
$68\%$ and $95\%$ confidence ellipses derived from the analytical
prediction, centered on the mean of the $300$ values. The panels also display
the one-dimensional histograms of the AP parameter estimates.

The analytical prediction gives
$\sigma(\alpha_\parallel)=0.013$ and $\sigma(\alpha_\perp)=0.0070$, with
$\mathrm{Cov}[\alpha_\parallel,\alpha_\perp]=-3.7\times10^{-5}$. To quantitatively compare 
these with the numerical estimates, Table~\ref{tab:validation_AP} reports the ratio between
the analytical and numerical estimates, with uncertainties propagated from the
bootstrap, i.e. we draw $N_{\rm boot}=8000$ sets of 300
(\textsc{Minerva}) or 1000 (ELM) realisations with replacement, recompute the
numerical covariance for each set, and take the standard deviation across the sets. Since defining confidence regions from the Fisher matrix implicitly
assumes that the AP estimates are Gaussian distributed, Table~\ref{tab:validation_AP}
also reports the fraction of realisations falling within the predicted $68\%$
and $95\%$ confidence ellipses. These are consistent with the expected values
within  $2.7\%$ and $1.2\%$, showing that the
Gaussian approximation provides an accurate description of the distribution of
the AP estimates.
The analytical prescription therefore reproduces the AP covariance block
within the precision allowed by the number of realisations available. We further demonstrate in appendix \ref{app:robustenss _heapcal} that this framework remains accurate even when considering a lower number of realisations for the calibration.

\begin{table}
\caption{Ratio between analytical and numerical estimates of the AP covariance
block.}
\label{tab:validation_AP}
\centering
\small
\setlength{\tabcolsep}{4pt}
\begin{tabular}{|lccc|}
\hline
 & \multicolumn{2}{c}{\textsc{Minerva}} & ELM \\
 \hline
 & $P_\ell$ & $\xi_\ell$ & $P_\ell$ \\
\hline
$\sigma(\alpha_\parallel)/\sigma_{\alpha_\parallel, \rm num}$                  & $0.997\pm0.038$ & $1.021\pm0.040$ & $0.991\pm0.032$ \\
$\sigma(\alpha_\perp)/\sigma_{\alpha_\perp, \rm num}$                      & $0.967\pm0.039$ & $0.980\pm0.043$ & $1.055\pm0.024$ \\
${\rm Cov}(\alpha_\parallel,\alpha_\perp)/{\rm Cov}_{\rm num}$  & $1.12\pm0.19$   & $1.16\pm0.20$   & $0.965\pm0.082$ \\
\hline
$f_{68}$ [\%]                               & $67.9$ & $67.6$ & $71.9$ \\
$f_{95}$ [\%]                               & $94.3$ & $95.0$ & $96.1$ \\
\hline
\end{tabular}
\tablefoot{Uncertainties are propagated from the bootstrap uncertainty of the
numerical estimate. $f_{68}$ and $f_{95}$ are the fractions of realisations within
the predicted 68\% and 95\% confidence ellipses.}
\end{table}

\begin{figure*}[tbp]
    \centering
\includegraphics[width=0.8\textwidth]{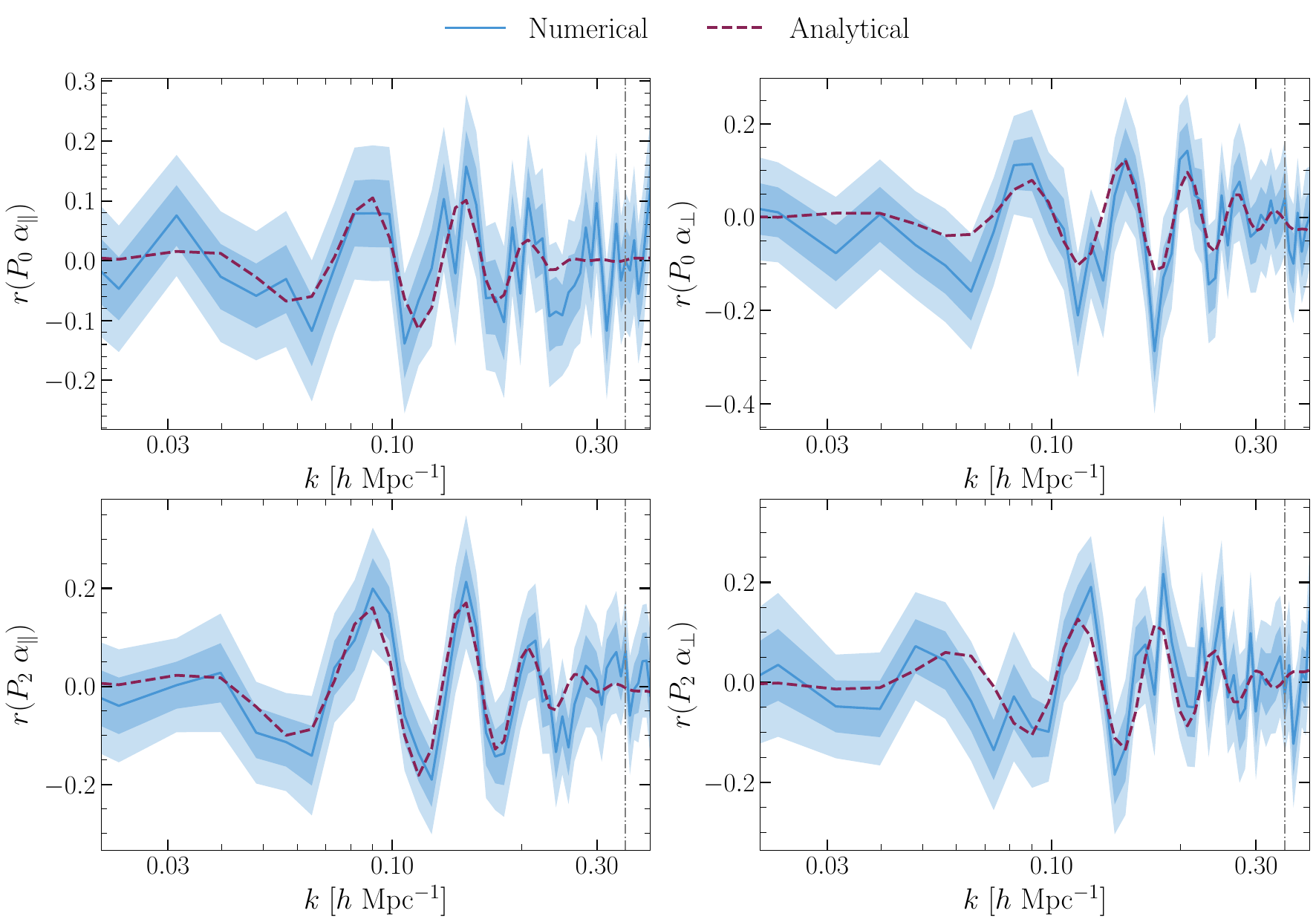}
\caption{Cross-covariance between the pre-reconstruction power spectrum
multipoles and the reconstructed $\alpha_{\parallel}$ and $\alpha_{\perp}$,
normalised by the square root of the product of the analytical variances of
the corresponding multipole and of the AP parameter. The solid line is the
numerical estimate, with the shaded areas indicating its $1\sigma$ and
$2\sigma$ uncertainties from 8000 bootstrap resamplings; the dashed line is
the analytical prediction (same analytical normalisation is applied to
both). The vertical dot-dashed line marks
$k_{\rm max}=0.35\,h\,\mathrm{Mpc}^{-1}$. It delimits the scales entering the
data vector of the cosmological analyses. Also, the range over
which the analytical prediction is calibrated: the best-fit template
parameters at which the derivatives and the Fisher matrix are evaluated are
obtained from fits up to this wavenumber, so that beyond it the analytical
curve is an extrapolation (i.e. the same model evaluated outside its calibration range, not a numerical extrapolation of the curve, e.g. with a power law or a spline).}
    \label{fig:CrossPre-Post+errors}
\end{figure*}

We next validate the analytical cross-covariance of
Eq.~\eqref{eq:Cross_Cov_Fisher} between the pre-reconstruction power spectrum
multipoles and the post-reconstruction AP parameters, against the numerical
estimate obtained from the full set of 300 individual fits. The analytical
prediction is evaluated at the best-fit values obtained by fitting the mean of
the 300 realisations. Note that this involves the best-fit parameters of both
the post- and the pre-reconstruction templates, the latter entering the Jacobian
of Eq.~\eqref{Jacobian}.
In Fig.~\ref{fig:CrossPre-Post+errors} we show the cross-covariance
normalised by the square root of the product of the analytical variances of
the corresponding multipole and of the AP parameter,
\begin{equation}
r(P_\ell,\alpha_i)=\frac{\mathrm{Cov}\big[P_\ell(k),\alpha_i\big]}
{\sqrt{\mathrm{Cov}^{\rm an}\big[P_{\ell}(k),P_{\ell}(k)\big]\;\mathrm{Cov}^{\rm an}\big[\alpha_i,\alpha_i \big]}}.
\end{equation}
We apply the same analytical normalisation to both the numerical and the
analytical cross-covariance. We find that the analytical prediction is in good
agreement with the numerical estimate.
A global test on the whole cross-covariance block, stacking both multipoles and
both AP parameters and weighting the residuals with the bootstrap covariance of
the numerical estimate, gives a reduced $\chi^2$ of $1.04.$
We stress, however, that the precision of this comparison is
limited by the noise of the numerical estimate, whose bootstrap uncertainty
around the acoustic scale ranges from $25\%$ to $47\%$, depending on the
multipole and on the AP parameter considered.
A more stringent comparison is presented in
Sect.~\ref{sec:results_elm_validation}, where the larger number of
realisations reduces both the noise of the numerical estimate and the size
of the bootstrap uncertainties.
Beyond the comparison with the numerical estimate, Fig.~\ref{fig:CrossPre-Post+errors}  is
informative in two further respects. As expected, the normalised
cross-covariance displays the same oscillatory pattern as the power
spectrum, confirming that the correlation between the two observables is
indeed encoded in the BAO feature. The figure also shows that the
normalised cross-covariance reaches values of about $10\%$ for all
multipoles, with the largest correlation found between the quadrupole and
$\alpha_{\parallel}$. Therefore an isotropic treatment of the cross-covariance, such as that of
\citet{Philcox_2020}, would miss a dominant contribution. The correlation between the two observables is
thus small but not negligible, and its impact on the cosmological
constraints is quantified in Sect.~\ref{sec:Impact on cosmological analysis}.

\subsubsection{\textsc{Minerva}: Configuration space}
\begin{figure}[tbp]
    \centering
\includegraphics[width=\columnwidth]{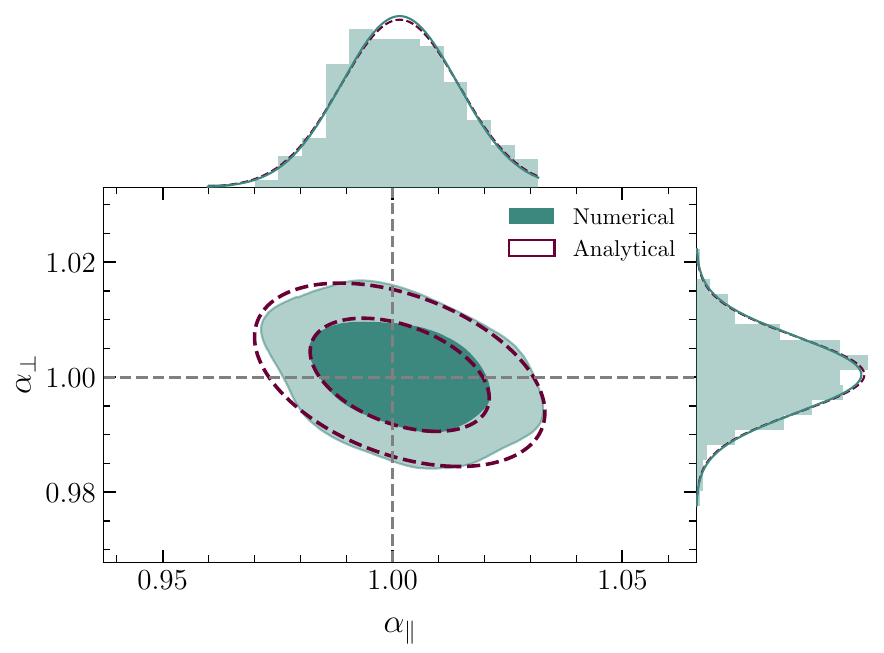}
\caption{Same as Fig.~\ref{fig:Alpha2Dcenteredellpises}, but for the two-point correlation function multipoles}
   \label{fig:Alpha2Dcenteredellpises_xi} 
\end{figure}
\label{sec:results_Minerva_confspace}
\begin{figure*}[tbp]
    \centering
\includegraphics[width=0.8\textwidth]{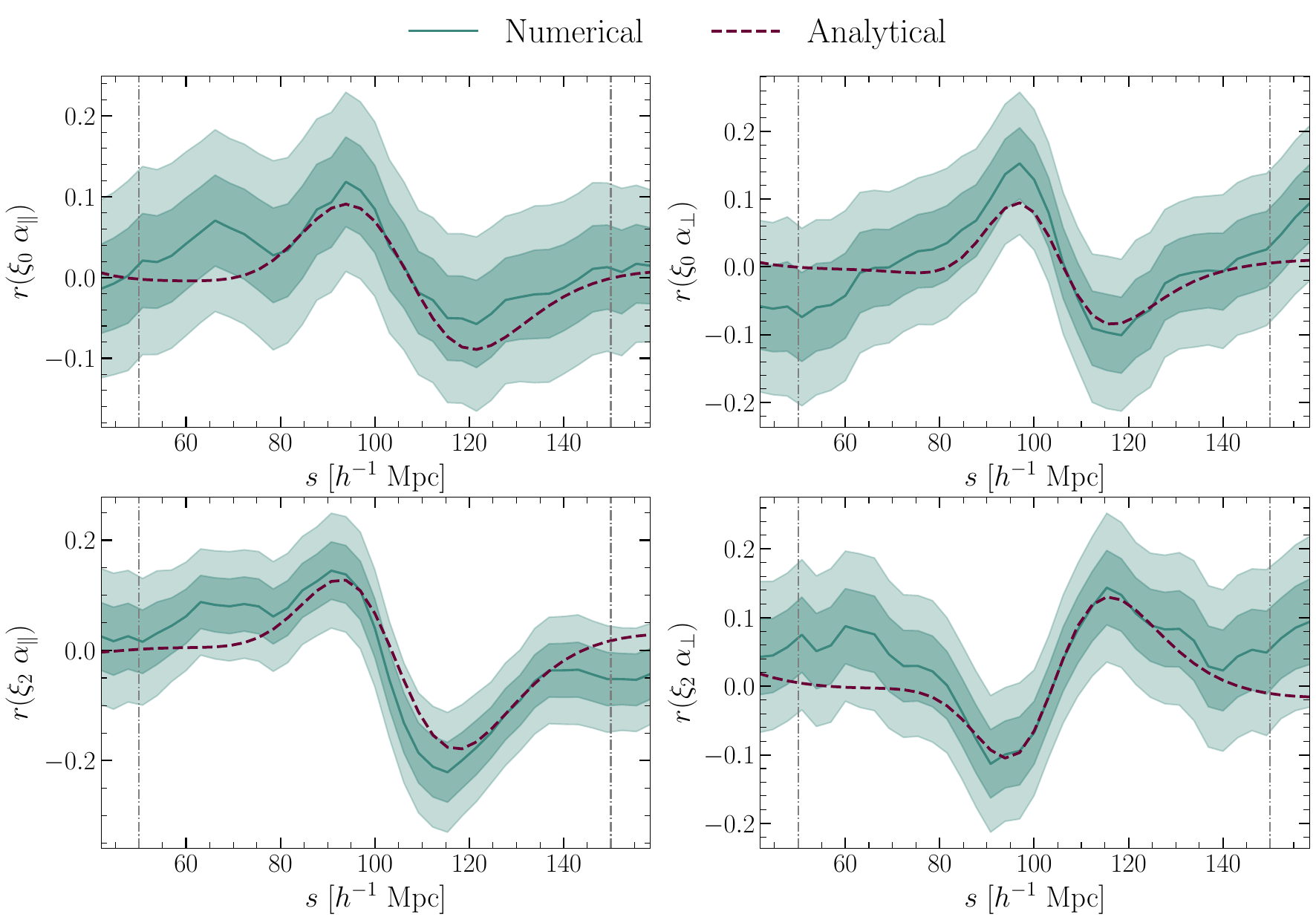}
\caption{Same as Fig.~\ref{fig:CrossPre-Post+errors}, but for the two-point correlation function multipoles. The vertical dot-dashed lines mark $50 < s < 150\,h^{-1}\mathrm{Mpc}$,
the range entering the data vector and over which the analytical prediction is
calibrated (see Sect.~\ref{sec:results}); outside it the analytical curve is an
extrapolation (in the same sense as in Fig.~\ref{fig:CrossPre-Post+errors}).}
    \label{fig:CrossPre-Post+errors2pcf}
\end{figure*}

We repeat the same validation in configuration space, fitting the
correlation-function multipoles of each of the 300 realisations. The resulting
$\alpha_\parallel$--$\alpha_\perp$ distribution and the predicted confidence
ellipses are shown in Fig.~\ref{fig:Alpha2Dcenteredellpises_xi}. In this case the analytical prediction gives $\sigma(\alpha_\parallel)=0.013$,
$\sigma(\alpha_\perp)=0.0065$ and $\mathrm{Cov}[\alpha_\parallel,\alpha_\perp]=-3.5\times10^{-5}$,
similar to those obtained in Fourier space. These agree with the numerical ones
within their bootstrap uncertainty, and the fractions of realisations
within the $68\%$ and $95\%$ ellipses are consistent with the expected values
(Table~\ref{tab:validation_AP}).
The corresponding normalised cross-covariance is shown in
Fig.~\ref{fig:CrossPre-Post+errors2pcf}. As in Fourier space, the analytical
prediction follows the numerical estimate within the bootstrap uncertainties, and
the global test gives a reduced $\chi^2$ of $0.96$.
In configuration space, however, the correlation is localised rather than
oscillatory: it peaks around the acoustic scale and is consistent with zero
elsewhere. This is the same behaviour seen in Fourier space, as in the
correlation function the BAO feature is a localised peak, and the derivative of
the template with respect to the AP parameters is therefore non-zero only around
it. The smoothness of the numerical estimate does not reflect a lower noise, but
the strong correlation between neighbouring bins in configuration space, where
each bin receives contributions from all Fourier modes. The normalised
cross-covariance again reaches about $10\%$ for all multipoles.

\subsubsection{ELM catalogues}
\label{sec:results_elm_validation}

The same validation exercise is repeated for the ELM catalogues in
each redshift bin. Here our interest is primarily driven by their proximity
to a realistic data analysis setup, in which the survey geometry affects
the reconstruction, the covariance of the multipoles, and the modelling.

\begin{figure}[tbp]
    \centering
\includegraphics[width=\columnwidth]{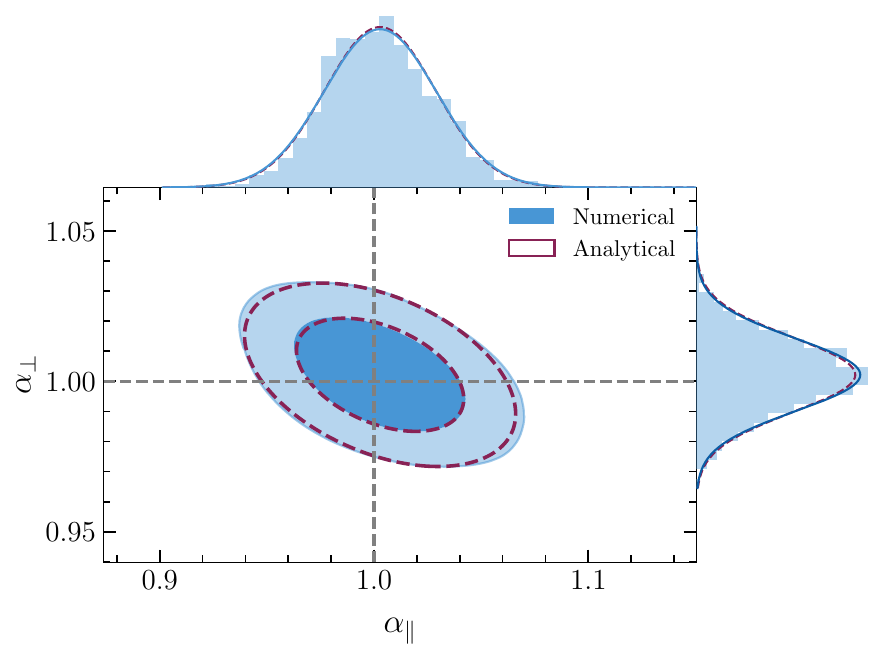}
\caption{Same as Fig.~\ref{fig:Alpha2Dcenteredellpises}, but for the ELM catalogues, shown here for the second redshift bin ($z_{\rm eff}=1.2$).}
   \label{fig:Alpha2D_ELM} 
\end{figure}

\begin{figure*}[tbp]
    \centering
\includegraphics[width=0.8\textwidth]{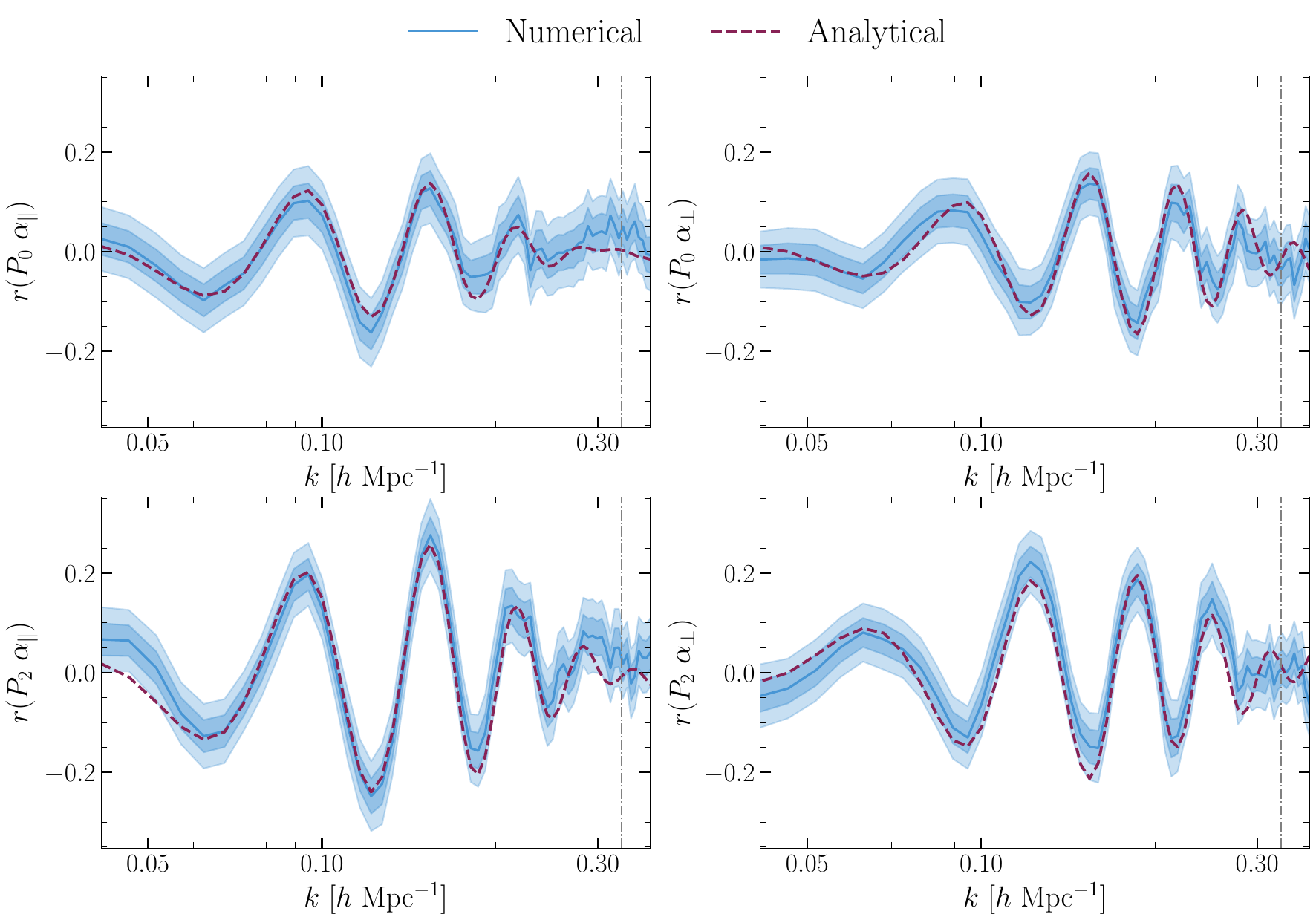}
\caption{Same as Fig.~\ref{fig:CrossPre-Post+errors}, but for the ELM catalogues, shown here for the second redshift bin ($z_{\rm eff}=1.2$).}
    \label{fig:CrossPre-Post_ELM}
\end{figure*}

For illustration we show results only for the second redshift bin
($z_{\rm eff}=1.2$); the remaining bins yield consistent results.
The BAO covariance validation is shown in Fig.~\ref{fig:Alpha2D_ELM}. The analytical estimate yields
$\sigma(\alpha_\parallel)=0.026$, $\sigma(\alpha_\perp)=0.013$ and
$\mathrm{Cov}[\alpha_\parallel,\alpha_\perp]=-1.4\times10^{-4}$.
The predicted $\sigma(\alpha_\parallel)$ and
${\rm Cov}(\alpha_\parallel,\alpha_\perp)$ agree with the numerical ones within
their bootstrap uncertainty, while $\sigma(\alpha_\perp)$ is overestimated by
$5.6\%$, i.e. $2.4$ times its bootstrap uncertainty
(Table~\ref{tab:validation_AP}). While invisible in
Fig.~\ref{fig:Alpha2D_ELM}, this difference is resolved thanks to the large
number of realisations, which determine the numerical $\sigma(\alpha_\perp)$ to
a precision of $\simeq2\%$. The analytical prescription is in any case
conservative, as it slightly overestimates rather than underestimates the
uncertainty on $\alpha_\perp$.
Regarding the cross-covariance between the pre-reconstruction multipoles and the
post-reconstruction $\alpha$ parameters, the larger number of realisations
shrinks the bootstrap uncertainties and makes the BAO feature more clearly
visible than in the \textsc{Minerva} case, confirming that the
analytical prediction follows the numerical estimate within the bootstrap
uncertainties (Fig.~\ref{fig:CrossPre-Post_ELM}). The global test gives a reduced $\chi^{2}$ of $1.01$.
We also note that the correlation is slightly stronger than in the
\textsc{Minerva} case, reaching more than $20\%$ for the quadrupole. Since
this is the configuration closest to a realistic survey analysis, it is
also the most relevant one in which to assess the impact of neglecting the
cross-covariance, which we quantify in
Sect.~\ref{sec:Impact on cosmological analysis}.

\subsection{Impact on cosmological analysis}
\label{sec:Impact on cosmological analysis}

In this section we first compare the cosmological parameter
estimation obtained with our analytical prescription against the one
obtained with a numerical cross-covariance. Having established the level of
agreement between the two, we then use the analytical prescription to
quantify the impact of neglecting the FS--BAO cross-covariance, and thereby
assess whether it will have to be accounted for in the forthcoming analyses
of Stage~IV surveys. 

\subsubsection{Comparison with the numerical covariance}

After directly comparing the analytical and numerical covariances in
Sect.~\ref{sec:validation}, we now assess the impact on the cosmological
posteriors of the two prescriptions for the covariance matrix of the joint
data vector defined in Sect.~\ref{sec:joint_spec}. In the \textit{analytical} case, both the AP
covariance block and the FS--BAO cross-covariance are computed following
Sect.~\ref{sec:cross-cov} while in the \textit{numerical} case, both are
estimated numerically. In both cases the FS
auto-covariance is kept fixed to its analytical form so that
any difference in the resulting posteriors can be attributed to the AP and
cross-covariance blocks.
The marginalised constraints from the joint FS+BAO analysis of the
\textsc{Minerva} simulations are listed in Table~\ref{tab:results_pk} for
Fourier space and in Table~\ref{tab:results_xi} for configuration space.

Throughout we report only $h$, $\ln(10^{10}A_s)$ and $\omega_c$, the
parameters best constrained by galaxy clustering analyses. To quantify the level
of agreement between the two posterior distributions we consider the shifts of
the one-dimensional marginalised means and the differences in the corresponding
uncertainties. Shifts are expressed in units of $\sigma$, where $\sigma$ denotes the
marginalised uncertainty obtained with the analytical prescription, so that they
measure the displacement of the posterior relative to the precision of the
measurement itself.

For the \textsc{Minerva} simulations the largest shift is found in $h$ being below $0.06\sigma$
in Fourier space and $0.04\sigma$ in configuration space, for $\omega_{c}$ and $\ln(10^{10}A_s)$ the shift is below $0.04\sigma$ both in Fourier and configuration space, so that the choice of prescription does not displace the recovered
values and could also be associated to simple noise in the sampling.

Lastly, we turn to the ELM analysis, where the combined four-bin likelihood
provides a more stringent test of the analytical
framework. As reported in Table~\ref{tab:results_pk_ELM}, the analytical
and numerical cross-covariance prescriptions yield nearly
identical marginalised constraints, with all the shifts below $0.03\sigma$ and the largest being in $h$, confirming
that the analytical framework
generalises reliably to a realistic survey-like setting with a non-trivial
survey geometry. We also report the corresponding marginalised constraints
in Table~\ref{tab:results_pk_ELM}.

While the recovered mean values are in excellent agreement, the marginalised
uncertainties do differ. The difference is systematic only for $h$, whose
analytical uncertainty is larger than the numerical one by $4.4\%$, $9.2\%$ and
$4.3\%$ in the \textsc{Minerva} Fourier-space, configuration-space and ELM
analyses, respectively; for $\ln(10^{10}A_s)$ and $\omega_c$ the differences do
not have a consistent sign across datasets (Tables~\ref{tab:results_pk}--\ref{tab:results_pk_ELM}).
This is expected, since $h$ is the parameter most sensitive to
the BAO information, and hence to the blocks that are being replaced.
Rather than an inaccurate description of the cross-covariance, this
difference might be due to the bias affecting the inverse of a mock-based
covariance, which makes the resulting constraints artificially tight. Since the largest difference is found in configuration space, we have
further investigated this behaviour there by repeating the analysis with the
numerical cross-covariance estimated from subsets of $75$ and $150$
realisations: the uncertainty on $h$ is underestimated by $30\%$, $16\%$ and
$10\%$ for $75$, $150$ and $300$ realisations respectively, converging towards
the analytical result as the number of realisations increases, as expected if
the difference originates from the noise of the mock-based estimate. In the standard case, in which
the whole covariance is estimated from the mocks, this bias can be
accounted for by a scalar correction factor
\citep{Hartlap:2006kj,Percival:2013sga}. Here no such correction is available,
since only the AP and cross-covariance blocks are estimated numerically. We
also note that the larger number of realisations available for the ELM
catalogues is partly compensated by the larger data vector of the four-bin
joint analysis, so that the level of this bias is comparable in the two
cases, as confirmed by the similar values of $4.4\%$ and $4.3\%$ quoted
above. The analytical prescription is by construction free from this
effect.
Having established that the two prescriptions recover
consistent central values, and that the residual difference in the
uncertainties likely originates from the mock-based estimate rather than from the
analytical one, we now use it to quantify the impact of neglecting the
cross-covariance.

\begin{figure*}[h]
    \centering
    \begin{minipage}[b]{0.48\textwidth}
        \centering
        \includegraphics[width=\textwidth]{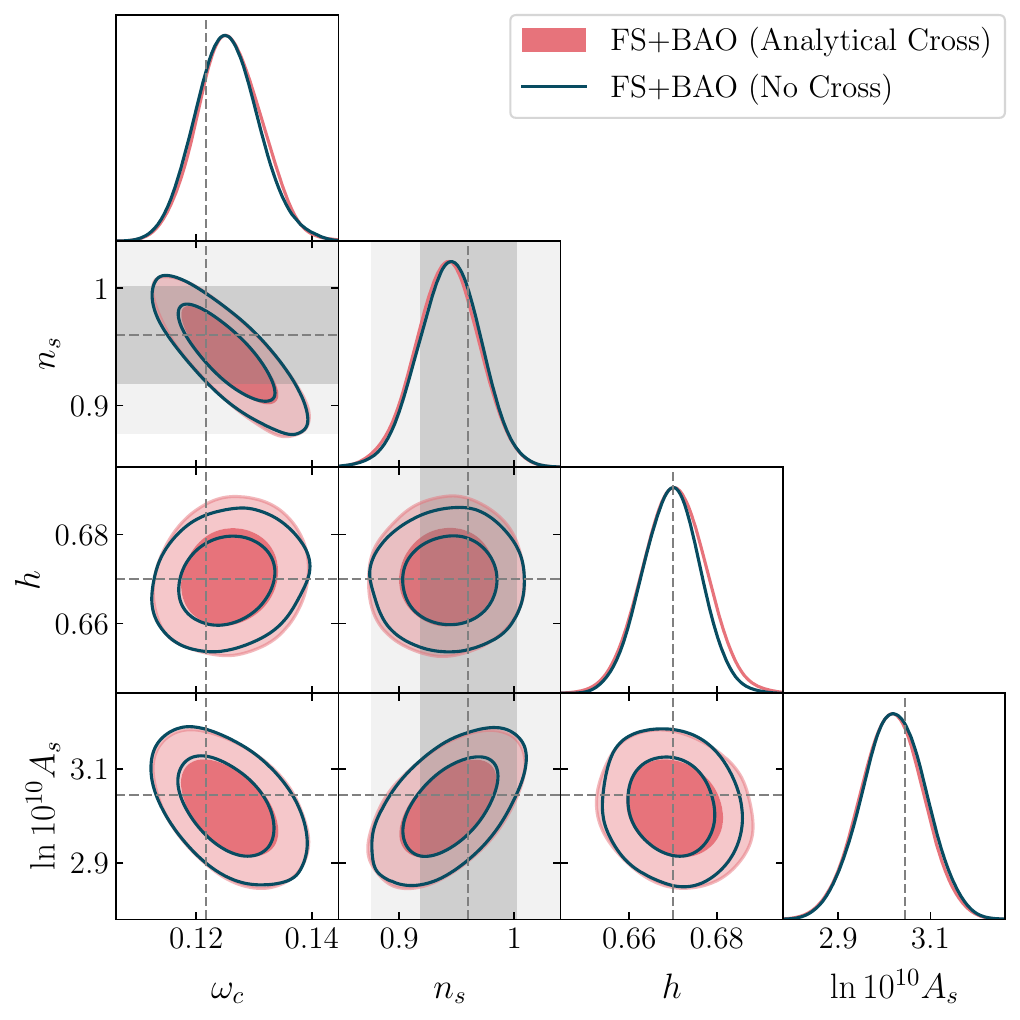}
    \end{minipage}
    \hfill
    \begin{minipage}[b]{0.48\textwidth}
        \centering
        \includegraphics[width=\textwidth]{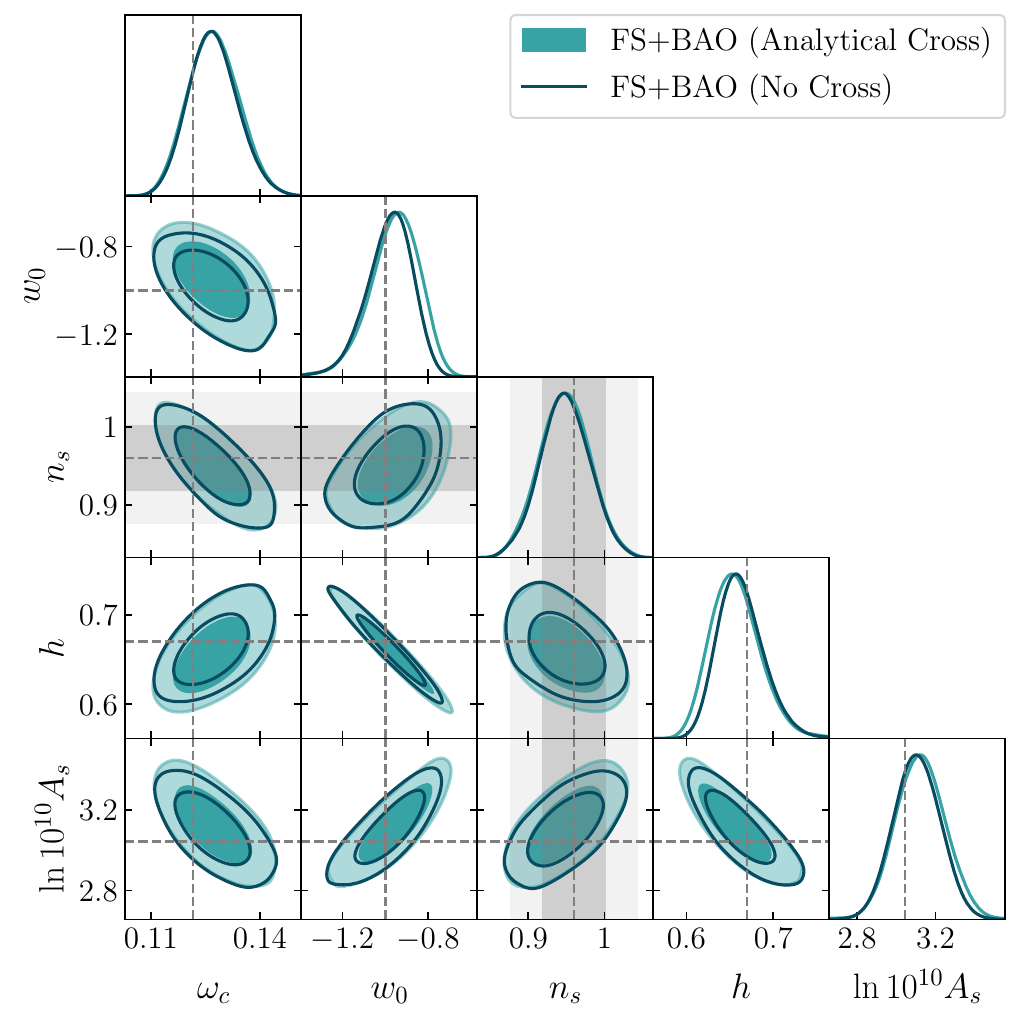}
    \end{minipage}
    \caption{Posterior distributions from the joint FS+BAO analysis of the
ELM catalogues, comparing the case in which the analytical FS--BAO
cross-covariance is included (filled) with the case in which the
cross-covariance block is set to zero (empty contours), for $\Lambda$CDM
(left) and $w$CDM (right). In both cases the AP and FS covariance blocks
are the analytical ones, so that the only difference is the
cross-covariance term. Dashed lines mark the fiducial parameter values and
the grey bands show the $1\sigma$ and $2\sigma$ ranges of the prior on
$n_{\rm s}$.}
    \label{fig:ELM_crossvsnocross}
\end{figure*}

\begin{table}[htbp]
\centering
\small
\setlength{\tabcolsep}{5pt}
\renewcommand{\arraystretch}{1.5}
\caption{Marginalized 68\% credible intervals for the cosmological 
parameters from the \textsc{Minerva} Fourier-space analysis.}
\label{tab:results_pk}
\begin{tabular}{|l c c c|}
\hline
Parameter & FS+BAO & FS+BAO & FS+BAO \\
          & (Analytical)  & (Numerical) & (No cross) \\
\hline
$h$               & $0.6950\pm0.0071$ & $0.6946\pm0.0068$ & $0.6952\pm0.0066$ \\
$\ln(10^{10}A_s)$ & $3.089\pm0.098$   & $3.087\pm0.098$   & $3.085\pm0.096$ \\
$\omega_c$        & $0.1186\pm0.0066$ & $0.1187\pm0.0065$ & $0.1188\pm0.0065$ \\
\hline
\end{tabular}
\end{table}

\begin{table}[htbp]
\centering
\small
\setlength{\tabcolsep}{5pt}
\renewcommand{\arraystretch}{1.5}
\caption{Same as Table~\ref{tab:results_pk}, but for the configuration-space analysis.}
\label{tab:results_xi}
\begin{tabular}{|l c c c|}
\hline
Parameter & FS+BAO & FS+BAO & FS+BAO \\
          & (Analytical)   & (Numerical) & (No cross) \\
\hline
$h$               & $0.6942\pm0.0071$ & $0.6944\pm0.0065$ & $0.6946\pm0.0067$ \\
$\ln(10^{10}A_s)$ & $3.152\pm0.181$   & $3.146\pm0.182$   & $3.150\pm0.180$ \\
$\omega_c$        & $0.1174\pm0.0090$ & $0.1177\pm0.0085$ & $0.1174\pm0.0087$ \\
\hline
\end{tabular}
\end{table}

\begin{table}[htbp]
\centering
\small
\setlength{\tabcolsep}{5pt}
\renewcommand{\arraystretch}{1.5}
\caption{Marginalized 68\% credible intervals for the cosmological 
parameters from the ELM combined four-bin Fourier-space analysis.}
\label{tab:results_pk_ELM}
\begin{tabular}{|l c c c|}
\hline
Parameter & FS+BAO & FS+BAO & FS+BAO \\
          & (Analytical)   & (Numerical) & (No cross) \\
\hline
$h$               & $0.6704\pm0.0073$ & $0.6702\pm0.0070$ & $0.6697\pm0.0065$ \\
$\ln(10^{10}A_s)$ & $3.016\pm0.068$   & $3.015\pm0.069$   & $3.021\pm0.069$ \\
$\omega_c$        & $0.1258\pm0.0055$ & $0.1259\pm0.0057$ & $0.1254\pm0.0055$ \\
\hline
\end{tabular}
\end{table}
\begin{figure}[tbp]
    \includegraphics[width=0.9\columnwidth]{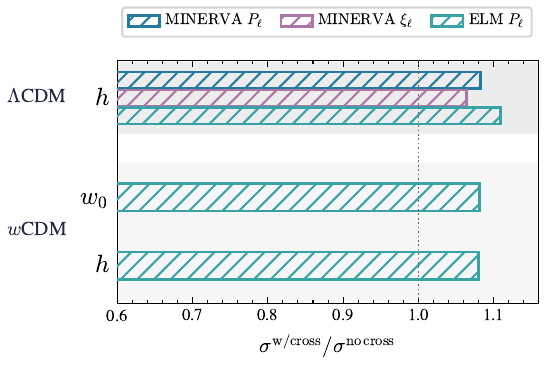}
    \caption{Ratio between the marginalised uncertainties obtained with and
without the FS--BAO cross-covariance, shown for the \textsc{Minerva}
simulations in Fourier ($P_{\ell}$) and configuration ($\xi_{\ell}$) space
and for the ELM catalogues in Fourier space, for both the $\Lambda$CDM and
$w$CDM analyses. Only the parameters affected by the cross-covariance are
reported; the remaining ones are unchanged to within the accuracy of the
posterior sampling. Values larger than unity indicate that neglecting the
cross-covariance underestimates the parameter uncertainties, and the dotted
line marks the case of no impact.}
    \label{fig:bars_inv}
\end{figure}

\subsection{Impact of neglecting the cross-covariance}

We next quantify the impact of neglecting the cross-covariance
between the pre-reconstruction multipoles and the post-reconstruction AP
parameters. This is of particular relevance because setting the
cross-covariance to zero is the only option available when the number of
simulations is insufficient to estimate it reliably and no analytical
prescription is at hand; quantifying the error introduced by that choice
therefore tells us whether such a prescription is needed at all. As in the
previous section, the two setups considered here are the analytical one
described above and its no-cross counterpart, obtained by setting all the
cross-covariance block elements to zero while leaving the AP and FS blocks
unchanged. The marginalised constraints obtained when the cross-covariance is
neglected are also reported in Tables~\ref{tab:results_pk},
\ref{tab:results_xi} and \ref{tab:results_pk_ELM}.
The comparison is summarised in Fig.~\ref{fig:bars_inv}, which for each
dataset and cosmological model shows the ratio between the marginalised
uncertainty obtained with the cross-covariance and the one obtained without
it, so that values above unity indicate that neglecting it underestimates the
corresponding error bar. Only the parameters for which the two prescriptions
differ appreciably are reported, the remaining ones being unchanged to within
the accuracy of the posterior sampling.
For the \textsc{Minerva} simulations the posterior means are
 shifted by less than $0.06\sigma$, while
the uncertainties are systematically underestimated with respect to the
case in which the cross-covariance term is retained. The only parameter for which the effect is
worth quoting is the Hubble parameter, whose uncertainty is underestimated by
$9\%$ and $8\%$ in the Fourier- and configuration-space analyses
respectively.

The same holds for the ELM catalogues, which provide the most realistic
configuration considered in this work: the posterior means are shifted by up
to $\simeq0.1\sigma$ for $h$, and its uncertainty is underestimated by $11\%$
(Fig.~\ref{fig:bars_inv}). Both effects are in line with the results from the
\textsc{Minerva} simulations, showing that this impact persists beyond the
idealised periodic-box configuration.
Given that the parameter most affected is precisely the one constrained by
the AP parameters, we repeated the analysis of the ELM catalogues in a
$w$CDM cosmology\footnote{We do not consider the $w_0w_a$CDM parametrisation
\citep{Chevallier:2000qy,Linder:2002et}, since this dataset constrains
$w_0$ and $w_a$ too weakly for the comparison to be informative: their
posteriors essentially fill the corresponding prior ranges, and the two
covariance prescriptions give indistinguishable results.}, where the AP parameters encode distances that depend on
both $h$ and $w_0$, so that the effect is expected to propagate to the dark
energy equation of state.
The $w$CDM analysis is performed with the TCM reparametrisation described
in Sect.~\ref{sec:joint_spec}, adopted identically with and without the
cross-covariance, so that the comparison is unaffected by this choice.
We show the contours for both the $\Lambda$CDM and $w$CDM case in Fig.~\ref{fig:ELM_crossvsnocross}.
Neglecting the cross-covariance displaces the central values of
$\ln(10^{10}A_s)$ $0.14\sigma$ 
and underestimates its uncertainties by $8\%$, while $\omega_c$ stays unbiased both in the mean values and in the constraints. As expected,
the largest shifts are found for $w_0$ and $h$, the parameters encoded in the AP
distances: with the analytical cross-covariance we obtain
$w_0=-0.957\pm0.118$ and $h=0.657\pm0.029$, to be compared with
$w_0=-0.982\pm0.109$ and $h=0.663\pm0.027$ when the cross-covariance is
neglected, i.e. central
values displaced by $0.22\sigma$ and $0.21\sigma$, in opposite directions,
along their degeneracy and uncertainties underestimated by $8\%$ in both $w_0$ and $h$ (see Fig.~\ref{fig:bars_inv}).

\section{Conclusions} \label{sec:conclusion}
Combining pre-reconstruction two-point statistics with post-reconstruction BAO information provides powerful constraints on cosmological parameters, particularly the Hubble parameter $H_{0}$. Achieving high-precision inference in this framework requires an accurate model for the FS--BAO cross-covariance.

In this work we derive a complete analytical description of this
cross-covariance. Our approach combines a total-derivative expansion of the
BAO estimator with a Fisher-matrix forecast of the post-reconstruction
parameter covariance. It also introduces an analytical Jacobian relating the pre-
and post-reconstruction multipoles, which generalises the unit-matrix
approximation adopted in previous work. Unlike earlier treatments, it retains
the full anisotropic information by treating $\alpha_\parallel$ and
$\alpha_\perp$ separately, and propagates the complete set of nuisance
parameters entering the BAO template. The formalism is developed both in
Fourier and in configuration space.

We validate our methodology against a suite of 300 periodic-box
$N$-body simulations (the \textsc{Minerva} suite). The analytical prediction
of the AP covariance block differs from the numerical one by less than $4\%$
on the parameter uncertainties and by $12$--$16\%$ on their covariance, a
difference comparable to the uncertainty of the numerical estimate itself. The
predicted $68\%$ and $95\%$ confidence regions enclose the expected
fraction of the individual best-fit values. For the cross-covariance between
the pre-reconstruction multipoles and the AP parameters, a $\chi^{2}$ test
built on the covariance of the numerical estimator gives reduced values of
$1.04$ and $0.96$ in Fourier and configuration space respectively. The
residual differences, visible at the largest and smallest scales, are
compatible with the noise of the numerical cross-covariance, whose own
uncertainty around the acoustic scale remains at the level of a few tens of
per cent even with 300 realisations.

In Appendix~\ref{app:robustenss _heapcal} we show that these results are
unchanged when the analytical covariance is calibrated on as few as 25
realisations. This makes the framework applicable whenever only a limited
number of simulations is available, since the calibration only requires a set
of best-fit parameters that reproduce the measured clustering signal.

We then extended the analysis to the Euclid Large Mocks, a suite of 1000
approximate $N$-body light-cone catalogues,
covering four redshift bins between $z=0.9$ and $z=1.8$ within a $30^\circ$-radius circular footprint of $2763\,\mathrm{deg}^2$. Unlike the \textsc{Minerva} boxes they carry an
actual survey footprint rather than a periodic volume, so that the geometry
affects the reconstruction, the covariance of the multipoles and the
modelling, which has to be convolved with the window mixing matrix. The successful validation carries over to this more demanding configuration. The
analytical and numerical AP covariance blocks differ by between $1\%$ and
$6\%$ depending on the entry, and the $\chi^{2}$ test on the cross-covariance
gives a reduced value of $1.01$ for $256$ degrees of freedom. These
differences should be read keeping in mind that the numerical covariance is
itself a noisy estimator, whose own uncertainty is at the per-cent level even
with 1000 realisations.

At the level of the cosmological posteriors the two prescriptions are
equivalent: in the joint FS+BAO analysis the marginalised means of $h$,
$\ln(10^{10}A_s)$ and $\omega_c$ agree to better than $0.06\sigma$ in all
three datasets, and the joint analysis of the four ELM redshift bins delivers
a ${\sim}1\%$ constraint on the Hubble parameter. The marginalised
uncertainties, on the other hand, do differ, with the analytical prescription
giving a $4$ to $9\%$ larger error on $h$, the parameter most sensitive to the
BAO information and hence to the blocks being replaced. The sign of this
difference is the same in all three datasets. For the configuration-space
analysis, where it is largest, we have verified that it decreases as the
number of realisations used for the numerical estimate grows, from $30\%$ with
$75$ realisations to $10\%$ with $300$, as expected if it originates from the
noise of the mock-based estimate rather than from the analytical description.

Finally, we quantified the impact of neglecting the cross-covariance
altogether. Setting the cross-covariance to zero leaves the \textsc{Minerva}
posterior means essentially unchanged, within $0.06\sigma$, but underestimates
the uncertainty on $h$ by $9\%$ and $8\%$ in Fourier and configuration space
respectively. The effect is larger in the more realistic ELM configuration,
where the error on $h$ is underestimated by $11\%$ and its mean displaced by
${\simeq}0.1\sigma$. Allowing the dark energy equation of state to vary, the
two parameters encoded in the AP distances are displaced in opposite
directions along their degeneracy, by $0.22\sigma$ in $w_0$ and $0.21\sigma$
in $h$, with both uncertainties underestimated by $8\%$.

Taken together, these results show that neglecting the cross-covariance
does have an impact, and that an analytical description offers a practical
alternative whenever the number of available mocks is insufficient to estimate
it reliably. The size of the impact is not universal and it grows in the more
realistic and more extended configurations we tested, from the periodic
\textsc{Minerva} boxes to the ELM light-cones, and from $\Lambda$CDM to
$w$CDM. Neglecting this component can therefore not be adopted as a default
choice in the analysis of real data from Stage~IV surveys.

Together with this paper we release a public routine\footnote{\url{https://gitlab.com/GiosueGambardella1998/joint_covariance}}
that implements the analytical cross-covariance framework presented here.
At the theoretical level, the Fourier- and configuration-space
formulations are fully equivalent; we choose to deliver the pipeline in
Fourier space because all the required ingredients -- in particular the survey window convolution via the mixing matrix -- are readily available
within existing spectroscopic analysis codes.

A natural extension of this work is the inclusion of higher-order statistics, such as the bispectrum or the three-point correlation function, where an analogous FS--BAO cross-covariance arises between pre- and post-reconstruction configurations. Beyond galaxy clustering, the same formalism could in principle be extended to cross-covariances involving FS, BAO and weak gravitational lensing, enabling fully consistent joint analyses in the era of Stage~IV multi-probe surveys.

\begin{acknowledgements}
G.G., M.C. and S.R. acknowledge support from the Spanish Ministerio de Ciencia, Innovación y Universidades, project PID2021-128989NB. E.Sa. and E.Se. are supported by
the INFN InDark grant. E.Se. acknowledges support from the Theory Grant 2023
`NeuMass' of the Italian National Institute for Astrophysics (INAF).
AGS is supported by the Deutsche Forschungsgemeinschaft (DFG, German Research Foundation) under Germany's Excellence Strategy – EXC 2094 – 390783311.

\end{acknowledgements}
\bibliography{cosmo.bib}

\appendix
\clearpage
\section{Validation of the analytical full-shape covariances}\label{app:autocov}

In this paper we use full-shape covariances for various purposes. We use post-reconstruction covariances to obtain the AP best-fit parameters from each mock realisation and to obtain theoretical predictions for the BAO covariance block (and hence for the cross-covariance). We use pre-reconstruction covariances to run the FS+BAO cosmological analysis. In most of these cases the numerical covariance is too noisy for the analysis, and we resort to analytical ones. Thus, we next validate the analytical full-shape covariances against numerical ones estimated from the simulations, directly at the covariance level.
 
In the case of \textsc{Minerva}, we adopt an analytical covariance based on the Gaussian prescription described in Eq.~\eqref{eq:data.Pcov}. The analytical covariance is evaluated by iteratively fitting the mean of the 300 pre-reconstruction power spectrum multipoles using the model described in Eq.~\eqref{Psg}, and the mean of the post-reconstruction ones using the BAO template of Eq.~\eqref{Ptotale}, and subsequently computing the covariance at the resulting best-fit parameter values.

\begin{figure*}[htbp]
\centering
\includegraphics[width=0.68\textwidth]{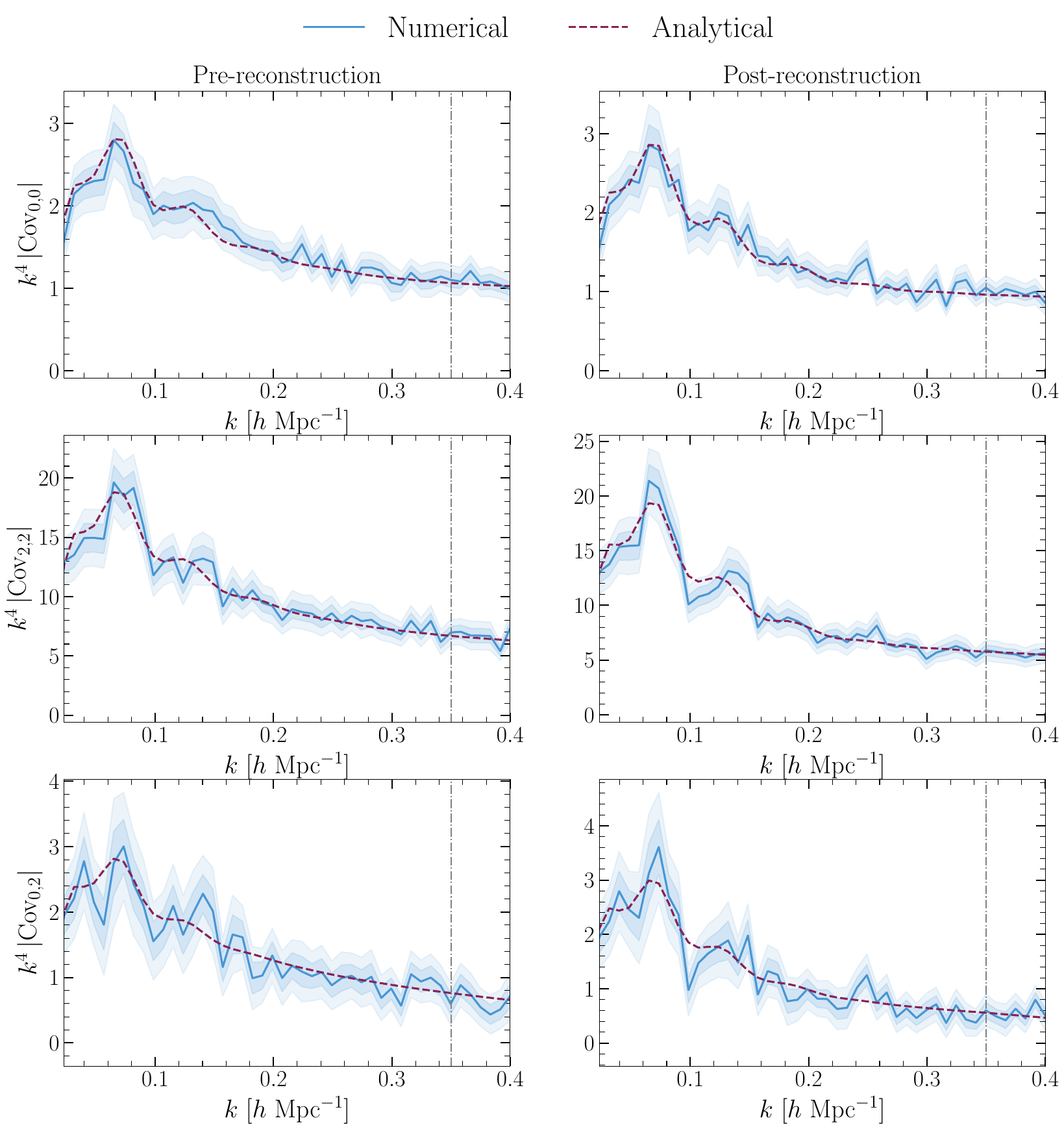}
\caption{Validation of the auto- and cross-covariance of the power spectrum multipoles, pre-reconstruction (left) and post-reconstruction (right). The solid line is the numerical estimate from the 300 \textsc{Minerva} realisations, with the shaded regions giving its $1\sigma$ and $2\sigma$ bootstrap uncertainties, and the dashed line is the analytical prediction. The vertical dot-dashed line marks the maximum wavenumber used in the fits.}
\label{fig:Autocov-pre}
\end{figure*}

\begin{figure*}[htbp]
\centering
\includegraphics[width=0.68\textwidth]{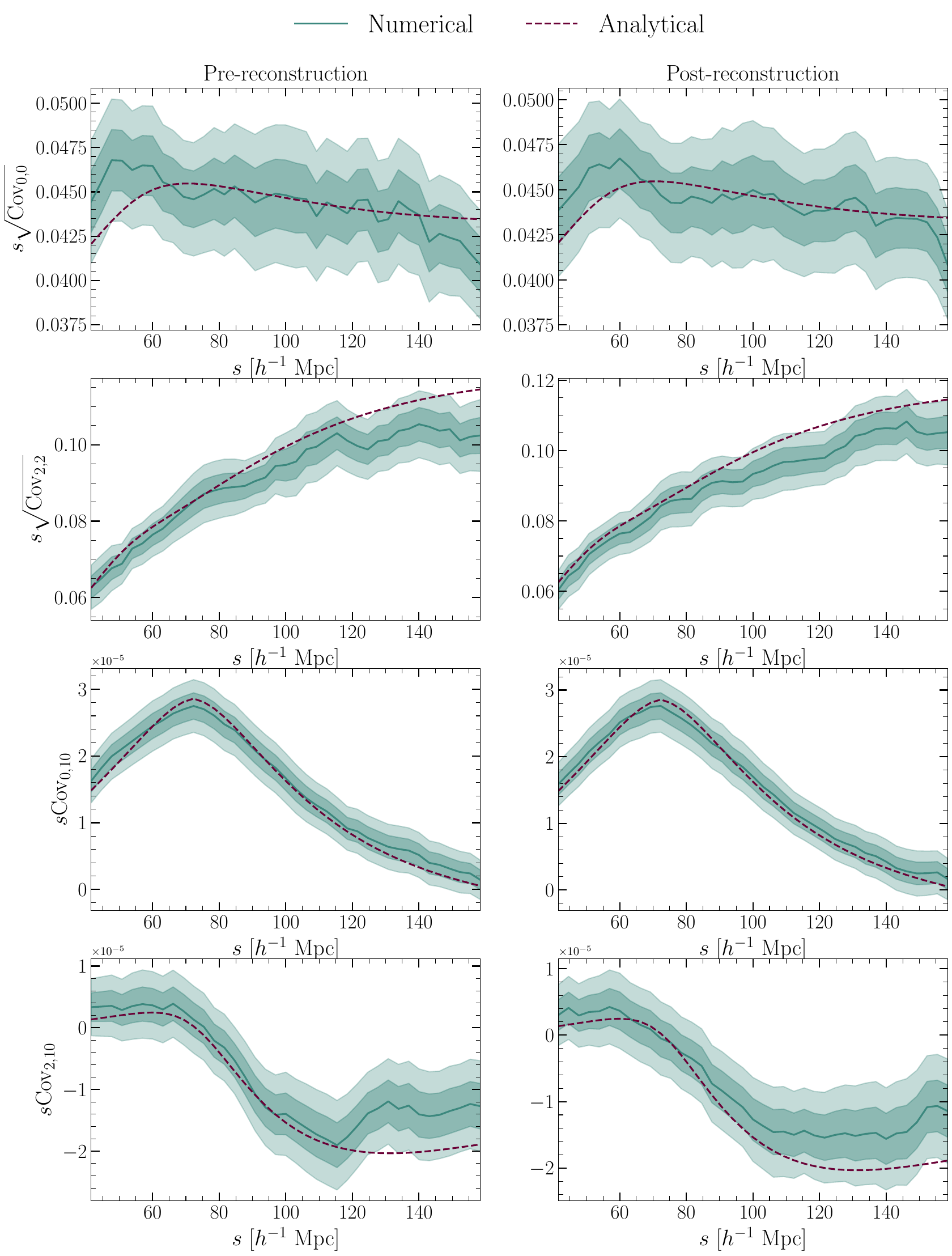}
\caption{Same as Fig.~\ref{fig:Autocov-pre}, but for the two-point correlation function multipoles. The two upper rows show $s\sqrt{\mathrm{Cov}^{\ell\ell}(s,s)}$ for $\ell=0$ and $\ell=2$; the two lower rows show the slices $s\,\mathrm{Cov}^{\ell 0}(s,s_{10})$, i.e. the covariance between $\xi_\ell(s)$ and the monopole in the $s_{10}$ bin. The solid line is the numerical estimate, with the shaded regions giving its $1\sigma$ and $2\sigma$ bootstrap uncertainties, and the dashed line is the analytical prediction.}
\label{fig:Autocov-pre2pcf}
\end{figure*}

Figure~\ref{fig:Autocov-pre} shows a comparison between the diagonal elements of the numerical covariance and the corresponding analytical covariance, before and after reconstruction, for the power spectrum multipoles. The shaded region indicates the uncertainty on the numerical covariance evaluated via bootstrap resampling of the realisations. We find good agreement between the analytical and numerical estimates within the expected uncertainties, validating the analytical approach adopted throughout this work.
Figure~\ref{fig:Autocov-pre2pcf} shows the analogous validation for the two-point correlation function covariance matrix. 
In addition to the diagonal elements $s\sqrt{\mathrm{Cov}^{\ell\ell}(s,s)}$, 
we also display selected off-diagonal slices $s\,\mathrm{Cov}^{\ell0}(s,s_{10})$ 
to probe the covariance structure beyond the diagonal. 
The analytical prescription reproduces the numerical estimates for both multipoles ($\ell=0,2$), within the 
bootstrap uncertainties. This confirms that the Gaussian analytical 
covariance provides a reliable description of the 2PCF multipole 
covariance matrix, consistent with the Fourier-space validation above.

\begin{figure*}[htbp]
\centering
\includegraphics[width=0.68\textwidth]{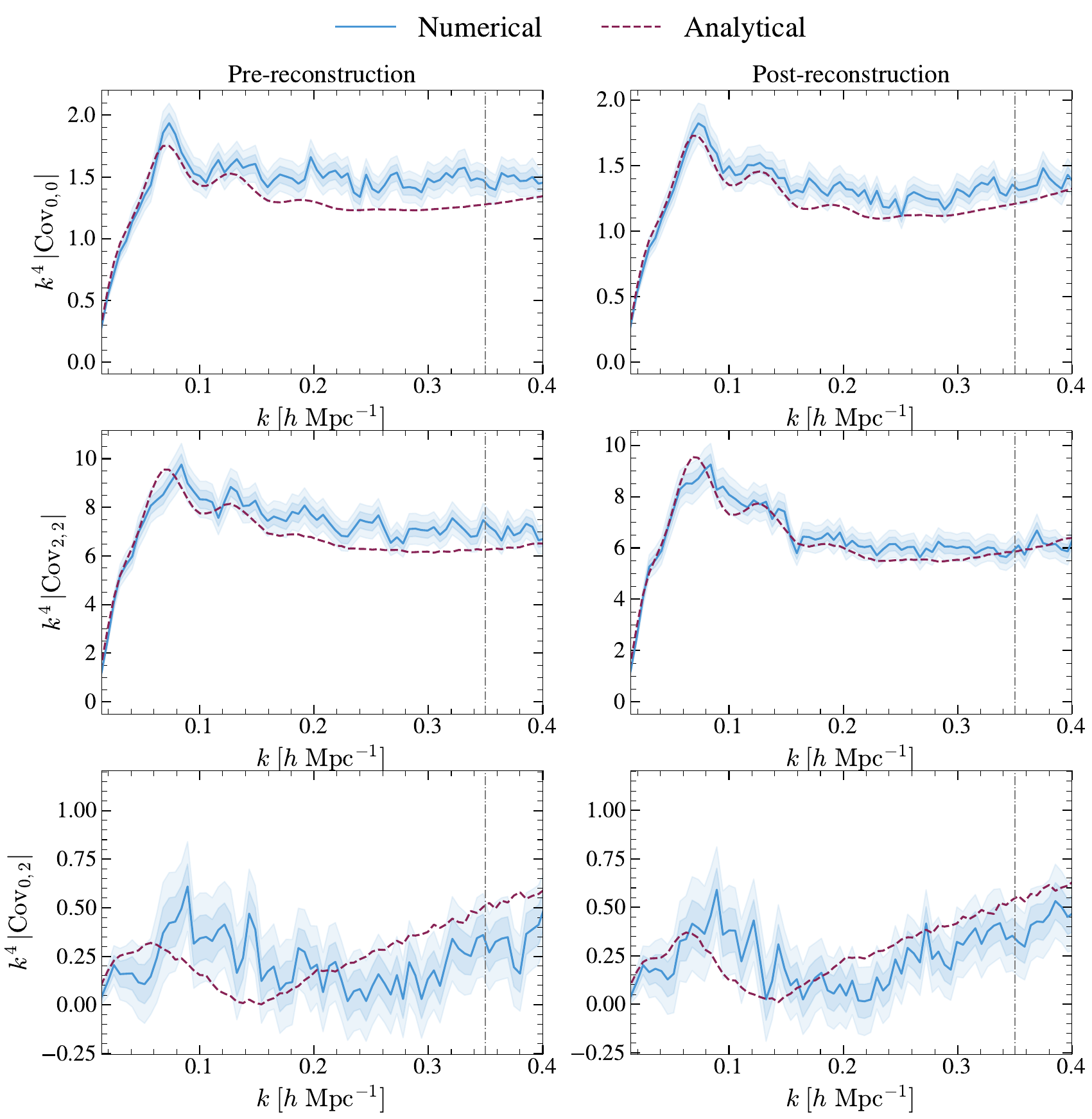}
\caption{Same as Fig.~\ref{fig:Autocov-pre}, but for the ELM catalogues, shown here for the second redshift bin ($z_{\rm eff}=1.2$). }
\label{fig:Autocov-ELM}
\end{figure*}

For the ELM catalogues we instead use the analytical covariance of
\citet{CamachoQuevedo_inprep}, which accounts for the survey window and for the non-Gaussian contribution (Sect.~\ref{sec:fs-cov}).
Figure~\ref{fig:Autocov-ELM} compares it with the numerical estimate from the
1000 ELM realisations for the second redshift bin ($z_{\rm eff}=1.2$), before
and after reconstruction. For the ELM catalogues the picture is slightly different than the
\textsc{Minerva} case. The covariance is well reproduced on large scales, while
on small scales the analytical prediction lies below the numerical estimate,
more evidently before reconstruction. This behaviour is investigated in
\citet{CamachoQuevedo_inprep}. For the purposes of this work the impact of this overall amplitude mismatch 
is very limited judging from the results in Sect.~\ref{sec:Impact on cosmological analysis} and 
Sect.~\ref{sec:results_elm_validation}.


\section{Derivatives of the two-point statistics }\label{derivativePk}

In this section we report, for clarity, all the analytical derivatives
entering Eq.~\eqref{Cross_Cov2}. Starting from Eq.~\eqref{Pell_obs} and the anisotropic BAO power spectrum template of
Eq.~\eqref{full:Beutler}, we compute
the derivatives of this template with respect to the full set of
parameters $\vec{\theta}=(\alpha_{\perp},\alpha_{\parallel},f,b_1,
\Sigma_{\perp},\Sigma_{\parallel},\Sigma_s)$. We begin 
with $\alpha_{\parallel}$ and $\alpha_{\perp}$, recalling the relation between
the distorted coordinates $\{k',\mu'\}$ and the true ones given in
Eq.~\eqref{eq:inverse_coords}. For
simplicity we define $Q(\mu)\equiv 1+\mu^{2}\left(F^{-2}-1\right)$,
so that $k'=k\,Q^{1/2}/\alpha_{\perp}$ and
$\mu'=\mu\,Q^{-1/2}/F$,
\begin{align}
    \label{derivalphapara}
    \frac{\partial P_{\ell}(k)}{\partial \alpha_{\parallel}} &= -\frac{P_{\ell}(k)}{\alpha_{\parallel}} + \left( \frac{r^{\mathrm{fid}}_s}{r_s} \right)^{3} \frac{2\ell + 1}{2 \alpha_{\perp}^{2} \alpha_{\parallel}} \int_{-1}^{1} \mathrm{d}\mu \biggl[ \frac{\partial P(k',\mu')}{\partial k'} \frac{\partial k'}{\partial \alpha_{\parallel}} \nonumber \\
    &+ \frac{\partial P(k',\mu')}{\partial \mu'} \frac{\partial \mu'}{\partial \alpha_{\parallel}} \biggr] \mathcal{L}_{\ell}(\mu) \nonumber \\
    &= -\frac{P_{\ell}(k)}{\alpha_{\parallel}} + \left( \frac{r^{\mathrm{fid}}_s}{r_s} \right)^{3} \frac{2\ell + 1}{2 \alpha_{\perp}^{2} \alpha_{\parallel}} \int_{-1}^{1} \mathrm{d}\mu \biggl[ -\frac{\partial P(k',\mu')}{\partial k'}\,\frac{k \mu^{2} \alpha_{\perp}}{\alpha_{\parallel}^{3}\, Q^{1/2}} \nonumber \\
    &+ \frac{\partial P(k',\mu')}{\partial \mu'} \left( \frac{\alpha_{\perp}^{3} \mu^{3}}{\alpha_{\parallel}^{4}\, Q^{3/2}} - \frac{\alpha_{\perp} \mu}{\alpha_{\parallel}^{2}\, Q^{1/2}} \right) \biggr] \mathcal{L}_{\ell}(\mu) \\
    \frac{\partial P_{\ell}(k)}{\partial \alpha_{\perp}} &= -\frac{2 P_{\ell}(k)}{\alpha_{\perp}} + \left( \frac{r^{\mathrm{fid}}_s}{r_s} \right)^{3} \frac{2\ell + 1}{2 \alpha_{\perp}^{2} \alpha_{\parallel}} \int_{-1}^{1} \mathrm{d}\mu \biggl[ \frac{\partial P(k',\mu')}{\partial k'} \frac{\partial k'}{\partial \alpha_{\perp}} \nonumber \\
    &+ \frac{\partial P(k',\mu')}{\partial \mu'} \frac{\partial \mu'}{\partial \alpha_{\perp}} \biggr] \mathcal{L}_{\ell}(\mu) \nonumber \\
    &= -\frac{2 P_{\ell}(k)}{\alpha_{\perp}} + \nonumber \\ &+\left( \frac{r^{\mathrm{fid}}_s}{r_s} \right)^{3} \frac{2\ell + 1}{2 \alpha_{\perp}^{2} \alpha_{\parallel}} \int_{-1}^{1} \mathrm{d}\mu \biggl[ \frac{\partial P(k',\mu')}{\partial k'} \left( \frac{k \mu^{2}}{\alpha_{\parallel}^{2}\, Q^{1/2}} - \frac{k\, Q^{1/2}}{\alpha_{\perp}^{2}} \right) \nonumber \\
    &+ \frac{\partial P(k',\mu')}{\partial \mu'} \left( \frac{\mu}{\alpha_{\parallel}\, Q^{1/2}} - \frac{\mu^{3}}{\alpha_{\parallel} F^{2}\, Q^{3/2}} \right) \biggr] \mathcal{L}_{\ell}(\mu)
\end{align}
The remaining parameters do not enter the coordinate transformation of
Eq.~\eqref{eq:inverse_coords}, so that $k'$ and $\mu'$ do not depend on them.
The derivatives of the multipoles are therefore simply the Legendre
projection of the derivatives of $P(k,\mu)$, which read
    \begin{align}
    &\frac{\partial P(k,\mu)}{\partial b_{1}} = \frac{2}{(b_1+f\mu^{2})} \ P(k,\mu)\label{eq:db1} \\
    &\frac{\partial P(k,\mu)}{\partial f} = \frac{2 \mu^{2}}{(b_1+f\mu^{2})} \ P(k,\mu) \label{eq:df} \\
    &\frac{\partial P(k,\mu)}{\partial\Sigma_{\parallel}} =
-k^{2}\mu^{2}\Sigma_{\parallel}
\left[P(k,\mu) - P^{\rm sm}(k,\mu)\right]\label{eq:dsi}\\
&\frac{\partial P(k,\mu)}{\partial\Sigma_{\perp}} =
-k^{2}(1-\mu^{2})\Sigma_{\perp}
\left[P(k,\mu) - P^{\rm sm}(k,\mu)\right]
\label{eq:dsi2}\\
    &\frac{\partial P(k,\mu)}{\partial \Sigma_{s}}= -\frac{2 k^{2} \mu^{2} \Sigma_s}{\left( 1 + \frac{k^2 \mu^2 \Sigma_s^2}{2} \right)} \ P(k,\mu) \label{eq:dsi3}
\end{align}
where $P^{\rm sm}(k,\mu)$ is defined in Eq.~\eqref{Psmoothed}. 

In configuration space, the derivatives with respect to
the nuisance parameters simply require a Hankel transform of the
expressions above, so there is no need to list them separately. The situation is different for the AP parameters: since the AP
distortion is applied differently from Eqs.~\eqref{eq:inverse_coords} and
\eqref{Pell_obs}, we start from Eq.~\eqref{eq:xiell_obs} and use the relation
between the distorted coordinates $\{s',\mu'\}$ and the true ones given in
Eq.~\eqref{eq:inverse_coord_2pcf}.

\begin{align}
    \label{derivalphaparaxi}
    \frac{\partial \xi_{\ell}(s)}{\partial \alpha_{\parallel}} &=  \frac{2\ell + 1}{2} \int_{-1}^{1} \mathrm{d}\mu \left [ \frac{\partial \xi(s',\mu')}{\partial s'} \frac{\partial s'}{\partial \alpha_{\parallel}} + \frac{\partial \xi(s',\mu')}{\partial \mu'} \frac{\partial \mu'}{\partial \alpha_{\parallel}}  \right ] \mathcal{L}_{\ell}(\mu) \nonumber \\
    &=  \frac{2\ell + 1}{2} \int_{-1}^{1} \mathrm{d}\mu \biggl [\frac{\partial \xi(s',\mu')}{\partial s'}  \frac{s \mu^{2} \alpha_{\parallel}}{\sqrt{\mu^2 \alpha_\parallel^2 + (1 - \mu^2) \alpha_\perp^2}} \nonumber \\
    &+ \frac{\partial \xi(s',\mu')}{\partial \mu' } \biggl ( \frac{ \mu }{\sqrt{\mu^2 \alpha_\parallel^2 + (1 - \mu^2) \alpha_\perp^2}} \nonumber \\
    &-\frac{\mu^{3}\,\alpha_\parallel^2}{\left(\mu^2 \alpha_\parallel^2 + (1 - \mu^2) \alpha_\perp^2\right)^{3/2}} \biggr ) \biggr ] \mathcal{L}_{\ell}(\mu)\\
    \frac{\partial \xi_{\ell}(s)}{\partial \alpha_{\perp}} &=  \frac{2\ell + 1}{2} \int_{-1}^{1} \mathrm{d}\mu \left [ \frac{\partial \xi(s',\mu')}{\partial s'} \frac{\partial s'}{\partial \alpha_{\perp}} + \frac{\partial \xi(s',\mu')}{\partial \mu'} \frac{\partial \mu'}{\partial \alpha_{\perp}}  \right ] \mathcal{L}_{\ell}(\mu) \nonumber \\
    &=  \frac{2\ell + 1}{2} \int_{-1}^{1} \mathrm{d}\mu \biggl [\frac{\partial \xi(s',\mu')}{\partial s'}  \frac{s (1-\mu^{2}) \alpha_{\perp}}{\sqrt{\mu^2 \alpha_\parallel^2 + (1 - \mu^2) \alpha_\perp^2}} \nonumber \\
    &- \frac{\partial \xi(s',\mu')}{\partial \mu' } \frac{(\mu -\mu^{3})\,\alpha_\parallel \alpha_\perp}{\left(\mu^2 \alpha_\parallel^2 + (1 - \mu^2) \alpha_\perp^2\right)^{3/2}} \biggr ] \mathcal{L}_{\ell}(\mu)
\end{align}

\section{Derivation of the Jacobian 
\texorpdfstring{$\partial P_\ell^{\text{pre-rec}}/\partial P_\ell^{\text{rec}}$}{}}
\label{app:jacobian}
\subsection{Fourier Space}
To derive the term entering Eq.~\eqref{Jacobian} we start from the
anisotropic power spectrum of Eq.~\eqref{full:Beutler}, which we evaluate
separately before and after reconstruction, denoting the two by
$P^{\text{pre-rec}}(k,\mu)$ and $P^{\text{rec}}(k,\mu)$. The two share the
same functional form and differ only in the values of the bias
parameters. Therefore 
\begin{align}
P^{\text{pre-rec}}(k,\mu) &=
\frac{\left(b_{1,\text{pre-rec}} + f_{\text{pre-rec}}\mu^2\right)^2}
     {\left(1 + \frac{k^2\mu^2\Sigma_{s,\text{pre-rec}}^2}{2}\right)^{2}}
\nonumber \\
&\times\Bigl[P^{\rm sm}_{\rm lin}(k) + P_w(k)\,
\mathrm{e}^{-\frac{k^2\mu^2\Sigma_{\parallel,\text{pre-rec}}^2
+ k^2(1-\mu^2)\Sigma_{\perp,\text{pre-rec}}^2}{2}}
\Bigr], \label{eq:pre-rec} \\
P^{\text{rec}}(k,\mu) &=
\frac{\left(b_{1,\text{rec}} + f_{\text{rec}}\mu^2\right)^2}
     {\left(1 + \frac{k^2\mu^2\Sigma_{s,\text{rec}}^2}{2}\right)^{2}}
\nonumber \\
&\times\Bigl[P^{\rm sm}_{\rm lin}(k) + P_w(k)\,
\mathrm{e}^{-\frac{k^2\mu^2\Sigma_{\parallel,\text{rec}}^2
+ k^2(1-\mu^2)\Sigma_{\perp,\text{rec}}^2}{2}}
\Bigr], \label{eq:post-rec}
\end{align}
where $P_w(k)\equiv P_{\rm lin}(k)-P^{\rm sm}_{\rm lin}(k)$ is the wiggle
component of the linear power spectrum.

Solving Eq.~\eqref{eq:post-rec} for $P_w(k)$ we obtain
\begin{align}
P_w(k) &= \Biggl[
\frac{P^{\text{rec}}(k,\mu)\left(1 + \frac{k^2\mu^2\Sigma_{s,\text{rec}}^2}{2}\right)^{2}}
     {\left(b_{1,\text{rec}} + f_{\text{rec}}\mu^2\right)^2}
- P^{\rm sm}_{\rm lin}(k)\Biggr] \nonumber \\
&\times \mathrm{e}^{\frac{k^2\mu^2\Sigma_{\parallel,\text{rec}}^2
+ k^2(1-\mu^2)\Sigma_{\perp,\text{rec}}^2}{2}}.
\end{align}
Substituting into Eq.~\eqref{eq:pre-rec},
\begin{equation}
P^{\text{pre-rec}}(k,\mu) = P^{\text{rec}}(k,\mu)\,R(\mu,k)\,
\mathrm{e}^{\frac{-k^2\Delta\Sigma^2(\mu)}{2}} + \text{(smooth)},
\end{equation}
where
\begin{align}
R(\mu,k) &\equiv
\frac{\left(b_{1,\text{pre-rec}} + f_{\text{pre-rec}}\mu^2\right)^2}
     {\left(b_{1,\text{rec}} + f_{\text{rec}}\mu^2\right)^2}\,
\frac{\left(1 + \frac{k^2\mu^2\Sigma_{s,\text{rec}}^2}{2}\right)^{2}}
     {\left(1 + \frac{k^2\mu^2\Sigma_{s,\text{pre-rec}}^2}{2}\right)^{2}}, \\
\Delta\Sigma^2(\mu) &\equiv
\mu^2\!\left(\Sigma_{\parallel,\text{pre-rec}}^2
           - \Sigma_{\parallel,\text{rec}}^2\right)
\nonumber \\
&\quad+ (1-\mu^2)\!\left(\Sigma_{\perp,\text{pre-rec}}^2
                       - \Sigma_{\perp,\text{rec}}^2\right).
\end{align}
where by ``smooth'' we denote all the terms proportional to
$P^{\rm sm}_{\rm lin}(k)$, which do not depend on $P^{\text{rec}}$ and
therefore vanish when the derivative is taken.
Projecting onto multipoles and expanding
\begin{equation}
P^{\text{rec}}(k,\mu) = \sum_{\ell''=0,2,4}
P_{\ell''}^{\text{rec}}(k)\,\mathcal{L}_{\ell''}(\mu)
\end{equation}
we obtain 
\begin{align}
P_\ell^{\text{pre-rec}}(k) &=
\frac{2\ell+1}{2}\int_{-1}^{1}\mathrm{d}\mu
\sum_{\ell''=0,2,4} P_{\ell''}^{\text{rec}}(k)
\nonumber \\
&\quad\times R(\mu)\,\mathcal{L}_{\ell''}(\mu)\,
\mathcal{L}_\ell(\mu)\,\mathrm{e}^{\frac{-k^2\Delta\Sigma^2(\mu)}{2}}
+ \text{(smooth)}.\label{eq:pre_post_multipoles}
\end{align}

Taking the derivative with respect to a given reconstructed multipole
$P_{\ell'}^{\text{rec}}(k)$ and using
$$\frac{\partial P_{\ell''}^{\text{rec}}}{\partial P_{\ell'}^{\text{rec}}}=\delta_{\ell''\ell'},$$
one obtains
\begin{equation}
\frac{\partial P_\ell^{\text{pre-rec}}}
     {\partial P_{\ell'}^{\text{rec}}} =
\frac{2\ell+1}{2}\int_{-1}^{1} \mathrm{d}\mu\,
R(\mu)\,\mathcal{L}_{\ell}(\mu)\,\mathcal{L}_{\ell'}(\mu)\,
\mathrm{e}^{\frac{-k^2\Delta\Sigma^2(\mu)}{2}}.
\end{equation}
This reduces to the identity when $R(\mu)=1$ and $\Delta\Sigma^2(\mu)=0$,
consistently with the approximation of \citet{Philcox_2020}.

\subsection{Configuration Space}
To derive the term entering Eq.~\eqref{crosscovxilalphapara} we repeat the
same derivation in configuration space, where the pre- and
post-reconstruction multipoles are related through Hankel transforms.
Starting from
\begin{equation}
\xi_\ell^{\text{pre-rec}}(s) =
\frac{i^\ell}{2\pi^2}\int_0^\infty
\mathrm{d}k\,k^2\,j_\ell(ks)\,P_\ell^{\text{pre-rec}}(k),
\end{equation}
and substituting Eq.~\eqref{eq:pre_post_multipoles}, we obtain
\begin{align}
\xi_\ell^{\text{pre-rec}}(s) &=
\frac{i^\ell}{2\pi^2}\,\frac{2\ell+1}{2}
\int_0^\infty \mathrm{d}k\,k^2\,j_\ell(ks)
\nonumber \\
&\quad\times \int_{-1}^{1} \mathrm{d}\mu\,
\sum_{\ell''=0,2,4}P_{\ell''}^{\text{rec}}(k)\,R(\mu)\,
\mathcal{L}_{\ell}(\mu)\, \mathcal{L}_{\ell''}(\mu)\,
\mathrm{e}^{-\frac{k^2\Delta\Sigma^2(\mu)}{2}}\nonumber \\
&+ \text{(smooth)}.
\end{align}
Defining
\begin{equation}
g_{\ell \ell''}(k) \equiv \frac{2\ell+1}{2}
\int_{-1}^{1} \mathrm{d}\mu\,R(\mu)\,
\mathcal{L}_{\ell}(\mu)\, \mathcal{L}_{\ell''}(\mu)\,
\mathrm{e}^{-\frac{k^2\Delta\Sigma^2(\mu)}{2}},
\end{equation}
and using the inverse Hankel transform
\begin{equation}
\label{eq:inv_hankel}
P_{\ell''}^{\text{rec}}(k) =
4\pi(-i)^{\ell''} \int_0^\infty \mathrm{d} s''\,{s''}^2\,
j_{\ell''}(ks'')\,\xi_{\ell''}^{\text{rec}}(s''),
\end{equation}
one obtains
\begin{align}
\label{eq:xi_pre_vs_rec}
\xi_\ell^{\text{pre-rec}}(s) &=
\frac{i^\ell}{2\pi^2}
\int_0^\infty \mathrm{d}k\,k^2\,j_\ell(ks)
\sum_{\ell''=0,2,4} 4\pi(-i)^{\ell''} g_{\ell \ell''}(k)
\nonumber \\
&\quad\times \int_0^\infty \mathrm{d} s''\,{s''}^2\,
j_{\ell''}(ks'')\,\xi_{\ell''}^{\text{rec}}(s'')
+ \text{(smooth)}.
\end{align}
Taking the derivative with respect to the reconstructed multipole at a
given separation, $\xi_{\ell'}^{\text{rec}}(s')$, and using
$$
\frac{\partial\xi_{\ell''}^{\text{rec}}(s'')}
     {\partial\xi_{\ell'}^{\text{rec}}(s')}
=\delta_{\ell'\ell''}\,\delta(s''-s'),$$
one obtains
\begin{equation}
\frac{\partial\xi_\ell^{\text{pre-rec}}(s)}
     {\partial\xi_{\ell'}^{\text{rec}}(s')}
= \frac{2}{\pi}\,i^{\,\ell-\ell'}\,{s'}^2
\int_0^\infty \mathrm{d} k\,k^2\,j_\ell(ks)\,g_{\ell\ell'}(k)\,j_{\ell'}(ks').
\end{equation}
Note that, unlike the Fourier-space Jacobian of Eq.~\eqref{Jacobian}, where
$P_\ell^{\text{pre-rec}}(k)$ depends on $P_\ell^{\text{rec}}(k)$ at the same
wavenumber, here the Hankel transforms prevent the kernel from reducing to
a pointwise relation, and all separations are coupled.

\section{Stability of the analytical covariances with a reduced
calibration sample}\label{app:robustenss _heapcal}

In this appendix we assess the stability of the analytical BAO and BAO-FS
cross-covariance when calibrated on a severely limited number
of simulations. Throughout the main text, the analytical covariances were calibrated on all 300 \textsc{Minerva} realisations; we refer to this as the high resolution (\textit{High-res}) calibration set.  We define a low resolution calibration case (\textit{Low-res}), in which only a single random subset of 25 of the 300 \textsc{Minerva} realisations are used to
compute the mean power spectrum (or correlation function)
multipoles and the subsequent template fit, while the remaining
analysis pipeline is unchanged.  This setup is representative
of scenarios in which only a limited number of
expensive simulations are available, such as
the \texttt{AbacusSummit} suite \citep{Maksimova_2021}.

Table~\ref{tab:bestfitvalues} lists the best-fit AP parameters
obtained from fitting the mean post-reconstruction spectra (or 2PCF) of the \textit{High-res} set or the \textit{Low-res} set.  
The two sets are in excellent agreement in terms of their AP parameters, both in Fourier and configuration space. Using the corresponding best-fit nuisance parameters in both cases, we then compute the analytical BAO covariance.

\begin{table}[ht]
\centering
\caption{AP parameters for the High-res and Low-res calibrations.}
\label{tab:bestfitvalues}
\renewcommand{\arraystretch}{1.3}
\begin{tabular}{|l c c|}
\hline
 & High-res calib. (300) & Low-res calib. (25) \\
\hline
\multicolumn{3}{|c|}{Fourier space} \\
\hline
$\alpha_{\parallel}$ & $1.0014 \pm 0.0140$ & $1.0006 \pm 0.0146$ \\
$\alpha_{\perp}$     & $1.0005 \pm 0.0073$ & $1.0002 \pm 0.0073$ \\
\hline
\multicolumn{3}{|c|}{Configuration space} \\
\hline
$\alpha_{\parallel}$ & $1.0009 \pm 0.0119$ & $1.0008 \pm 0.0125$ \\
$\alpha_{\perp}$     & $1.0003 \pm 0.0066$ & $0.9998 \pm 0.0065$ \\
\hline
\end{tabular}
\tablefoot{Obtained by fitting the mean multipoles of all 300 and of 25
realisations, respectively. We quote the MAP values and the standard deviation of the marginalised posterior.}
\end{table}

Rather than repeating the figures of Sect.~\ref{sec:results}, we quantify the
comparison with the same statistics adopted there, summarised in
Table~\ref{tab:validation_lowres}. For the BAO covariance, the \textit{Low-res}
predictions agree with the numerical estimates within $1.3$ $\times$ the bootstrap
uncertainty for every entry, with an accuracy comparable to that of the \textit{High-res} 
calibration (Table~\ref{tab:validation_AP}), and the predicted $68\%$ and $95\%$
confidence ellipses enclose the expected fractions of realisations. 

\begin{table}
\caption{Same as Table~\ref{tab:validation_AP}, but for the analytical covariance
calibrated on 25 \textsc{Minerva} realisations.}
\label{tab:validation_lowres}
\centering
\small
\setlength{\tabcolsep}{4pt}
\begin{tabular}{|lcc|}
\hline
 & $P_\ell$ & $\xi_\ell$ \\
\hline
$\sigma(\alpha_\parallel)/\sigma_{\alpha_\parallel, \rm num}$           & $1.023\pm0.039$ & $1.039\pm0.040$ \\
$\sigma(\alpha_\perp)/\sigma_{\alpha_\perp, \rm num}$                   & $0.949\pm0.038$ & $0.970\pm0.042$ \\
${\rm Cov}(\alpha_\parallel,\alpha_\perp)/{\rm Cov}_{\rm num}$          & $1.13\pm0.19$   & $1.16\pm0.20$ \\
\hline
$f_{68}$ [\%]                                                           & $68.6$ & $66.9$ \\
$f_{95}$ [\%]                                                           & $94.3$ & $95.0$ \\
\hline
\end{tabular}
\tablefoot{The numerical covariances used as benchmark are always estimated from
the full set of 300 \textsc{Minerva} realisations.}
\end{table}

The FS-BAO cross-covariance from the Low-res set is equally stable: the global $\chi^2$ test against the numerical estimate from 300 mocks gives reduced $\chi^2$ values (degrees of freedom) of $1.03$ (168) and $0.95$ (132) in Fourier and configuration space, against $1.04$ and $0.96$ for the High-res calibration. The analytical covariance is therefore insensitive to the size of the calibration sample, at least down to the $25$ realisations considered here.

\end{document}